\documentclass[final,3p,times,12pt]{elsarticle}

\usepackage{amssymb}
\usepackage{amsmath,bm}
\usepackage{hyperref}
\usepackage{caption}
\usepackage{graphicx}
\graphicspath{{./}{figures/}}
\setkeys{Gin}{draft=false}
\usepackage{float}
\usepackage{booktabs}
\usepackage{longtable}
\usepackage{array,multirow}

\biboptions{sort&compress}
\newlength{\tablecolumnwidth}
\newcolumntype{L}[1]{>{\raggedright\arraybackslash}p{#1\tablecolumnwidth}}
\newcolumntype{C}[1]{>{\centering\arraybackslash}p{#1\tablecolumnwidth}}
\hypersetup{
  pdfauthor={Zhaoyan Tian, Yinjian Zhao, Tongyu Li, Daren Yu},
  pdftitle={An Automated Framework for Magnetic-Circuit Optimization of HEMPT Based on Magnetic Separatrix Metrics and Differential Evolution}
}
\journal{Acta Astronautica}

\begin{document}
\begin{frontmatter}
\title{An Automated Framework for Magnetic-Circuit Optimization of HEMPT Based on Magnetic Separatrix Metrics and Differential Evolution}

\author[aff1]{Zhaoyan Tian}
\author[aff1]{Yinjian Zhao\corref{cor1}}
\author[aff1]{Tongyu Li}
\author[aff1]{Daren Yu}
\cortext[cor1]{Corresponding author. Email: \href{mailto:zhaoyinjian@hit.edu.cn}{zhaoyinjian@hit.edu.cn}}

\affiliation[aff1]{
  organization={School of Energy Science and Engineering},
  addressline={Harbin Institute of Technology},
  city={Harbin},
  postcode={150001},
  country={China}
}

\begin{abstract}
An automated framework was developed to optimize the terminal-magnet profile of a three-stage high-efficiency multistage plasma thruster (HEMPT). The framework combines parametric geometry generation, axisymmetric magnetostatic finite-element analysis, automatic extraction of the exit magnetic separatrix, and differential evolution. The optimization minimizes the axial span of the exit separatrix while limiting the radial magnetic-field contribution in the discharge-channel body. Compared with the unmodified baseline, the optimized stepped and trapezoidal profiles reduced the axial span by 42.50\% and 57.45\%, respectively. Both profiles satisfied the prescribed magnetic-field constraint. For the trapezoidal profile, all five independent differential evolution runs found the same best feasible design as exhaustive enumeration. Together, the five runs evaluated 30.3\% of the discrete trapezoidal design space. Furthermore, the proposed framework can be extended to other magnetic-circuit components and optimization objectives by adapting the design variables and evaluation criteria, thereby substantially reducing reliance on manual trial-and-error design adjustments.
\end{abstract}

\end{frontmatter}

\section*{Nomenclature}

\begingroup
\renewcommand{\theHtable}{nomenclature}
\begin{longtable}{p{0.20\textwidth} p{0.58\textwidth} p{0.14\textwidth}}
\toprule
\textbf{Symbol} & \textbf{Description} & \textbf{Unit} \\
\midrule
\endfirsthead
\toprule
\textbf{Symbol} & \textbf{Description} & \textbf{Unit} \\
\midrule
\endhead
\bottomrule
\endfoot
\(r,z\) & Radial and axial coordinates & mm \\
\(r_{\mathrm{i}},r_{\mathrm{o}}\) & Original inner and outer radii of the terminal magnet & mm \\
\(L_3\) & Axial length of the terminal magnet & mm \\
\(L_{\mathrm{s}},t_{\mathrm{s}}\) & Axial cut length and remaining radial thickness of the stepped profile & mm \\
\(t_{\mathrm{up}},t_{\mathrm{exit}}\) & Remaining thicknesses at the upstream and exit ends of the trapezoidal profile & mm \\
\(s_{\mathrm{start}},s_{\mathrm{end}}\) & Start and end of the inclined section measured from the upstream magnet face & mm \\
\(B_{\mathrm{r}},B_{\mathrm{z}}\) & Radial and axial magnetic flux density components & T \\
\(A_{\theta}\) & Azimuthal component of the magnetic vector potential & T\,m \\
\(\Psi\) & Axisymmetric magnetic flux function & Wb \\
\(z_0^{(1)},z_0^{(2)}\) & On-axis magnetic null positions on the initial and refined meshes & mm \\
\(z_0\) & Accepted refined axial magnetic null position & mm \\
\(z_{\mathrm{c}}\) & Axial intersection of the exit separatrix with the evaluation surface & mm \\
\(R_{\mathrm{eval}}\) & Radius of the cylindrical evaluation surface & mm \\
\(H_{\mathrm{sep}}\) & Axial span of the exit magnetic separatrix & mm \\
\(\Omega_{\mathrm{body}}\) & Channel-body region for field alignment evaluation & -- \\
\(J_{\mathrm{body}},J_{\mathrm{lim}}\) & Channel-body field alignment metric and its prescribed upper limit & -- \\
\(G,N_{\mathrm{P}}\) & Differential evolution generation index and population size & -- \\
\(F,C_{\mathrm{R}}\) & Mutation factor and crossover probability & -- \\
\end{longtable}
\endgroup
\setcounter{table}{0}

\section{Introduction}\label{sec:1}

The high-efficiency multistage plasma thruster (HEMPT) employs a series of annular permanent magnets with alternating magnetization directions to establish a multistage cusped magnetic-field topology. The resulting magnetic mirrors provide electron confinement within the discharge channel and reduce plasma--wall interactions~\cite{ref:01}. The magnetic-field distribution and topology are closely related to the geometric dimensions, relative positions, and magnetization directions of the permanent magnets and ferromagnetic components. In particular, the geometry of the terminal magnet directly influences the magnetic-field characteristics near the thruster exit and the configuration of the exit magnetic separatrix. Therefore, optimizing the terminal-magnet geometry is an important approach to modifying the magnetic-field topology of HEMPTs~\cite{ref:02}.

In recent years, considerable efforts have been devoted to the magnetic-circuit design and optimization of cusped-field thrusters. Hu \textit{et al.}~\cite{ref:02} experimentally varied the terminal- and middle-stage magnet lengths and found that the axial length of the terminal magnet ring plays an important role in shaping the discharge characteristics. Surrogate-assisted evolutionary algorithms have been used for multi-objective design optimization of cusped-field thrusters, with thrust, total efficiency, and specific impulse as the objectives~\cite{ref:03,ref:04}. Liu \textit{et al.}~\cite{ref:05} employed two-dimensional particle-in-cell simulations to investigate the influence of the exit magnetic separatrix angle on plume divergence, demonstrating that modifications to the exit magnetic topology could alter the electric-potential distribution and ion acceleration characteristics. Lewerentz and Schneider~\cite{ref:06} proposed a simplified analytical approach for optimizing the magnetic configuration of HEMP thrusters, while Puca \textit{et al.}~\cite{ref:07} developed a preliminary design methodology by integrating analytical models with an iterative two-dimensional magnetostatic solver.

Research at Harbin Institute of Technology (HIT) has also systematically investigated the effects of magnet geometry and magnetic topology on cusped-field thruster characteristics, including the relationship between the last magnetic separatrix and plume divergence~\cite{ref:HIT2021}. More recently, the introduction of a magnetic conduction sleeve was shown to modify the exit-region magnetic-flux topology and reduce plume divergence in a multi-cusped-field thruster~\cite{ref:Hu2025}. Li \textit{et al.} further investigated magnetic-field-related component effects in low-power cusped-field thrusters, including cathode magnetic shielding and the effects of anode material and aperture diameter on magnetic-field distribution and thruster operation~\cite{ref:LiCathode2026,ref:LiAnode2026}. 

These studies have provided valuable foundations for magnetic-circuit design and numerical optimization of cusped-field thrusters. However, further investigation is needed to establish a unified quantitative evaluation method for exit magnetic separatrices across different terminal-magnet geometries while preserving the magnetic-field characteristics in the main channel region.

Topology optimization has also been applied to electromagnetic circuit design for electric propulsion. Sanogo \textit{et al.}~\cite{ref:08} developed a topology optimization method for magnetic circuits used in electric propulsion. They later proposed the M-SIMP approach and applied it to Hall thruster magnetic circuits~\cite{ref:09}. Unlike these methods, the present study focuses on parametric optimization of the terminal-magnet geometry while retaining the existing magnetic-circuit topology.

To address these issues, an automated optimization framework is developed for the terminal-magnet geometry of a three-stage HEMPT. Two parameterized profiles, stepped and trapezoidal, are optimized while the discharge-channel geometry, upstream magnets, and material properties remain unchanged. The framework couples differential evolution with axisymmetric magnetostatic FEMM analysis and automatic extraction of the exit magnetic separatrix, minimizing its axial span, \(H_{\mathrm{sep}}\), subject to a constraint on the channel-body magnetic-field parallelism metric, \(J_{\mathrm{body}}\).

Compared with the original baseline configuration, the optimized stepped and trapezoidal designs achieve reductions of 42.50~\% and 57.45~\%, respectively, in the axial span of the magnetic separatrix, while satisfying the prescribed magnetic-field constraint in the channel-body region.

\section{Optimization Problem and Automated Framework}\label{sec:2}
\subsection{Magnetic Circuit Configuration and Design Variables}\label{sec:2-1}

\begin{figure}[H]
\centering
\includegraphics[width=.86\columnwidth,height=0.31\textheight,keepaspectratio]{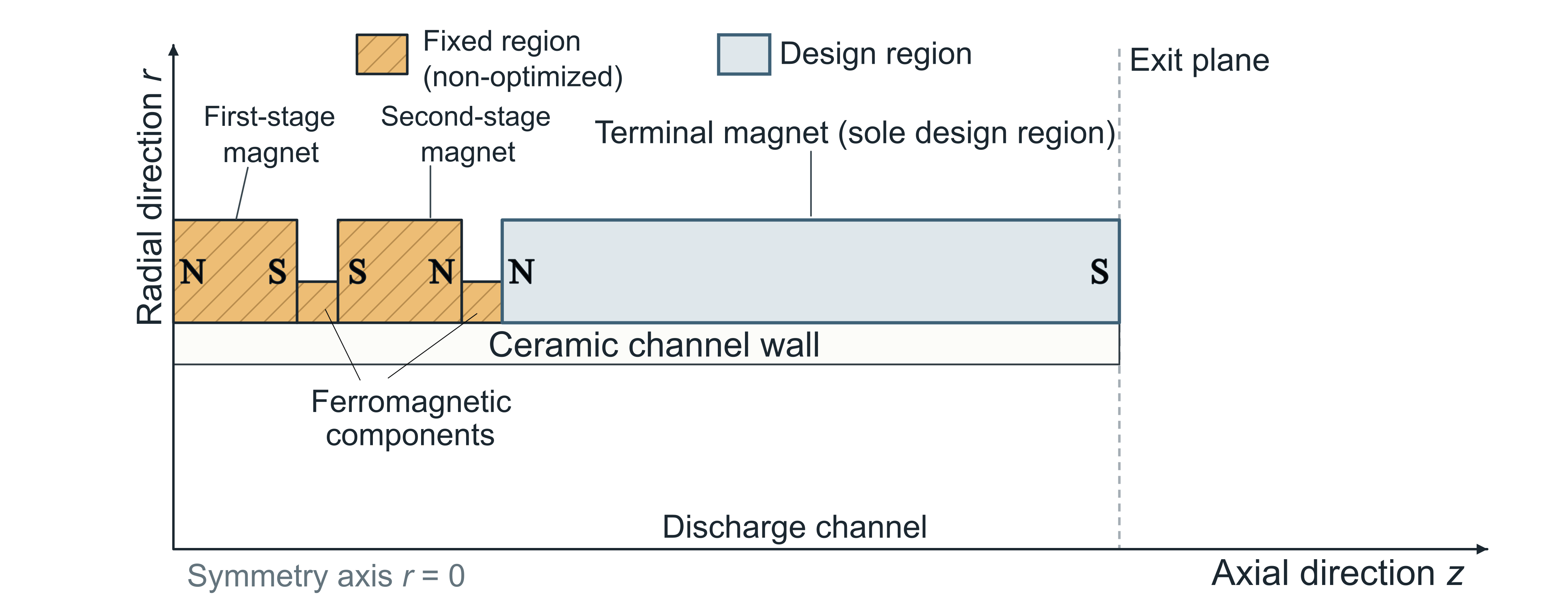}
\caption{Schematic of the three-stage HEMPT magnetic circuit and the terminal-magnet design region.}
\label{fig:01}
\end{figure}

Fig.~\ref{fig:01} shows the three-stage HEMPT magnetic circuit and the terminal-magnet design region. The optimization only varies the outer contour of the terminal magnet. Its inner radius and axial extent are fixed, as are the upstream magnetic circuit, discharge-channel geometry, material properties, and magnetization directions. The global coordinate system is defined with its origin at the intersection of the thruster symmetry axis and the axial plane passing through the upstream face of the first-stage magnet. The axial coordinate \(z\) increases downstream toward the thruster exit, and \(r\) denotes the radial distance from the symmetry axis.

For the terminal-magnet configuration indexed by \(g\), let \(x_i^{(g)}\) be its \(i\)th geometric design variable and \(n_g\) the total number of design variables. The design vector is

\begin{equation}
\bm{x}^{(g)} = \left( x_{1}^{(g)},x_{2}^{(g)},\ldots,x_{n_{g}}^{(g)} \right),
\label{eq:1}
\end{equation}

The number of variables $n_g$ and their geometric meanings can differ among configurations. Section~\ref{sec:3-1} illustrates this parameterization for stepped and trapezoidal terminal magnets.

\subsection{Objective Function and Design Constraints}\label{sec:2-2}

A magnetic separatrix is a surface that separates regions with distinct magnetic field-line connectivity. In the axisymmetric model, this surface intersects the meridional plane along a curve, and rotating this curve about the symmetry axis reconstructs the corresponding separatrix surface~\cite{ref:05,ref:06}. The azimuthal magnetic-field component vanishes in this model, and the magnetic flux density \(\bm{B}\) is therefore expressed as

\begin{equation}
\bm{B} = B_{\mathrm{r}}\bm{e}_{\mathrm{r}} + B_{\mathrm{z}}\bm{e}_{\mathrm{z}},
\label{eq:2}
\end{equation}

where \(B_{\mathrm{r}}\) and \(B_{\mathrm{z}}\) are the radial and axial components, and \(\bm{e}_{\mathrm{r}}\) and \(\bm{e}_{\mathrm{z}}\) are the corresponding unit vectors. By axisymmetry, the radial magnetic-field component vanishes on the symmetry axis. Therefore, the axial position of the on-axis magnetic null near the thruster exit, denoted by \(z_0\), is determined by

\begin{equation}
B_{\mathrm{z}}(0,z_{0}) = 0.
\label{eq:3}
\end{equation}

For an axisymmetric magnetic field, the magnetic flux function \(\mathnormal{\Psi}\) is defined as the total magnetic flux through a circular disk of radius \(r\) centered on the symmetry axis:

\begin{equation}
\mathnormal{\Psi} = 2\pi rA_{\theta}.
\label{eq:4}
\end{equation}

Here, \(A_{\theta}\) is the azimuthal component of the magnetic vector potential. The radial and axial magnetic-field components are related to the flux function by

\begin{equation}
B_{\mathrm{r}} = - \frac{1}{2\pi r}\frac{\partial\mathnormal{\Psi}}{\partial z},\quad\quad B_{\mathrm{z}} = \frac{1}{2\pi r}\frac{\partial\mathnormal{\Psi}}{\partial r}.
\label{eq:field-from-flux}
\end{equation}

Consequently, \(\bm{B} \cdot \nabla\mathnormal{\Psi} = 0\), indicating that the magnetic flux function remains constant along magnetic field lines. Since the flux function vanishes identically along the symmetry axis, the target exit separatrix is identified as the off-axis branch of the \(\mathnormal{\Psi} = 0\) contour that connects continuously to the selected on-axis magnetic null at \(z_{0}\).

The exit separatrix is traced from the on-axis magnetic null at \(z_0\) to the cylindrical surface at \(r=9\,\mathrm{mm}\), corresponding to the inner radius of the ceramic channel.

\begin{equation}
H_{\mathrm{sep}} = \max z - \min z.
\label{eq:separatrix-span}
\end{equation}

$H_{\mathrm{sep}}$ characterizes the axial extent of the separatrix over the evaluated region. Since the design objective is to reduce this axial extent, $H_{\mathrm{sep}}$ is adopted as the optimization objective for both terminal-magnet configurations.

Lewerentz and Schneider~\cite{ref:06} noted that a nearly axial magnetic field between adjacent cusps facilitates axial electron transport. They therefore considered field alignment near the center of a magnetic stage in the design of HEMP thruster magnetic circuits. Motivated by this design consideration, we impose an upper limit on the relative contribution of the radial field in the channel body. The design aim is therefore to reduce the axial span \(H_{\mathrm{sep}}\) of the exit separatrix while maintaining a predominantly axial magnetic field in the channel region adjacent to the central portion of the terminal magnet.

\begin{figure}[H]
\centering
\includegraphics[width=.92\columnwidth,height=0.37\textheight,keepaspectratio]{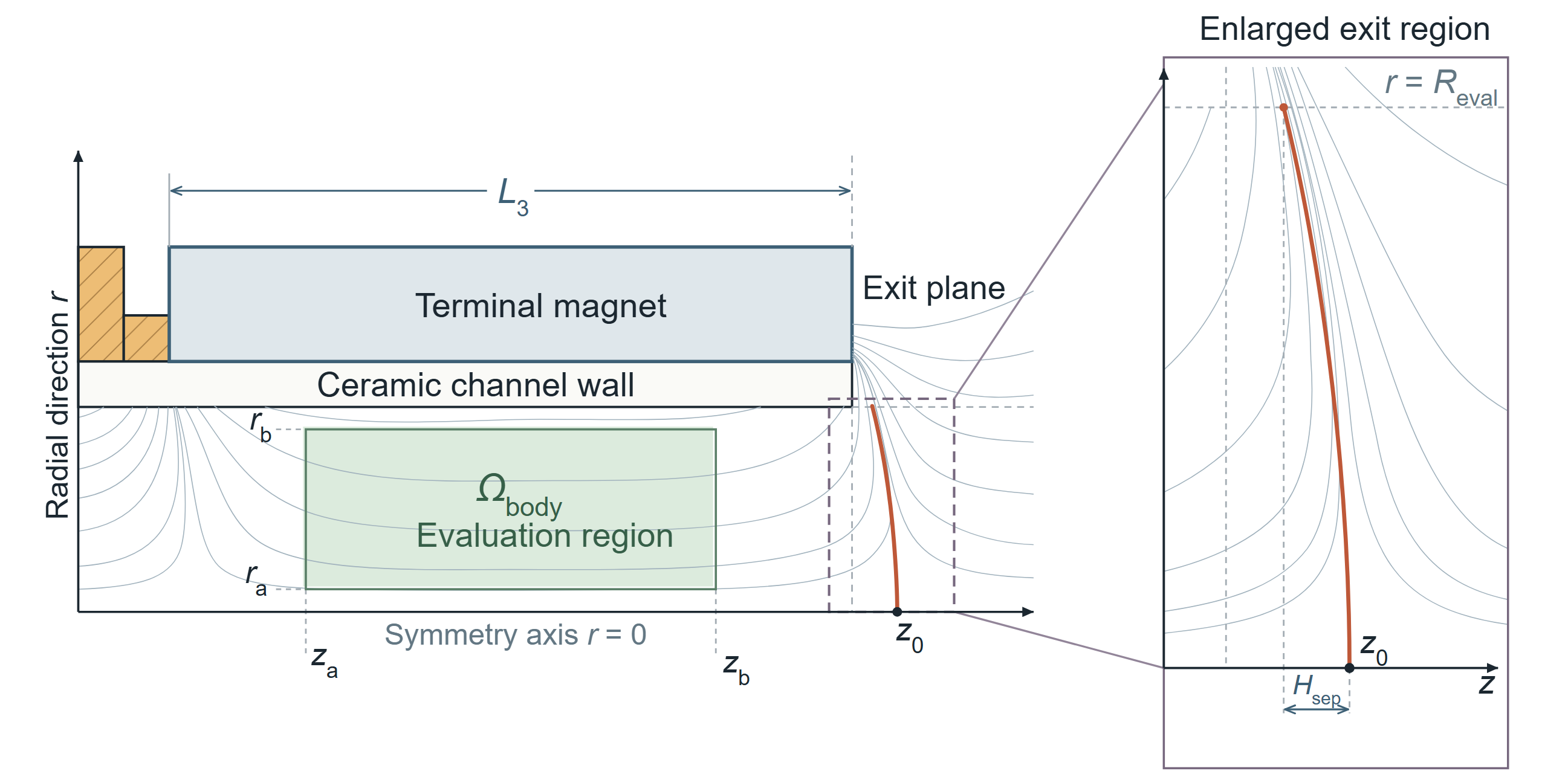}
\caption{Evaluation region for magnetic-field parallelism in the channel body.}
\label{fig:02}
\end{figure}

In the axisymmetric model, the radial magnetic-field component vanishes on the symmetry axis. We therefore evaluate field alignment over a region of finite radial extent within the channel body. The evaluation region \(\mathnormal{\Omega}_{\mathrm{body}}\) shown in Fig.~\ref{fig:02} extends radially from \(r_{\mathrm{a}} = 1\,\mathrm{mm}\) to \(r_{\mathrm{b}} = 8\,\mathrm{mm}\). Let \(L_{3}\) denote the axial length of the terminal magnet, the axial bounds \(z_{\mathrm{a}}\) and \(z_{\mathrm{b}}\) lie \(0.2L_{3}\) and \(0.8L_{3}\) downstream of its upstream face, respectively. This region spans the central portion of the channel alongside the terminal magnet and is used for both configurations.

A dimensionless field alignment metric \(J_{\mathrm{body}}\) is introduced to quantify the relative radial field contribution over this region. It is the ratio of the volume integral of the squared radial component to the volume integral of the squared field magnitude.

\begin{equation}
J_{\mathrm{body}} = \frac{\iint_{\mathnormal{\Omega}_{\mathrm{body}}}^{}B_{\mathrm{r}}^{2}\, r\,\mathrm{d}r\,\mathrm{d}z}{\iint_{\mathnormal{\Omega}_{\mathrm{body}}}^{}(B_{\mathrm{r}}^{2} + B_{\mathrm{z}}^{2})\, r\,\mathrm{d}r\,\mathrm{d}z}.
\label{eq:body-parallelism}
\end{equation}

A lower \(J_{\mathrm{body}}\) indicates a smaller relative contribution of the radial field over the evaluation region. Both terminal-magnet configurations use the prescribed threshold \(J_{\mathrm{lim}} = 0.01\). A candidate satisfies the field parallelism constraint when \(J_{\mathrm{body}} < J_{\mathrm{lim}}\).

Based on the design variables, objective, and constraint defined above, we formulate a common optimization problem for the two terminal-magnet configurations. For each configuration \(g\), let \(\mathcal{D}_{g}\) denote the set of design vectors that satisfy the prescribed variable bounds, discretization intervals, and geometric requirements. The optimization problem is

\begin{equation}
\begin{aligned}
\min_{\bm{x}^{(g)} \in \mathcal{D}_{g}} & H_{\mathrm{sep}}\left( \bm{x}^{(g)} \right) \\
\text{s.t.}\quad & J_{\mathrm{body}}\left( \bm{x}^{(g)} \right) < J_{\mathrm{lim}}.
\end{aligned}
\label{eq:design-optimization}
\end{equation}

The stepped and trapezoidal terminal-magnet configurations are described using separate design-variable vectors and parametric geometry mappings, but are optimized under the same objective function and magnetic-field constraint.

\subsection{Automated Optimization Framework}\label{sec:2-3}

\begin{figure}[H]
\centering
\includegraphics[width=.92\columnwidth,height=0.43\textheight,keepaspectratio]{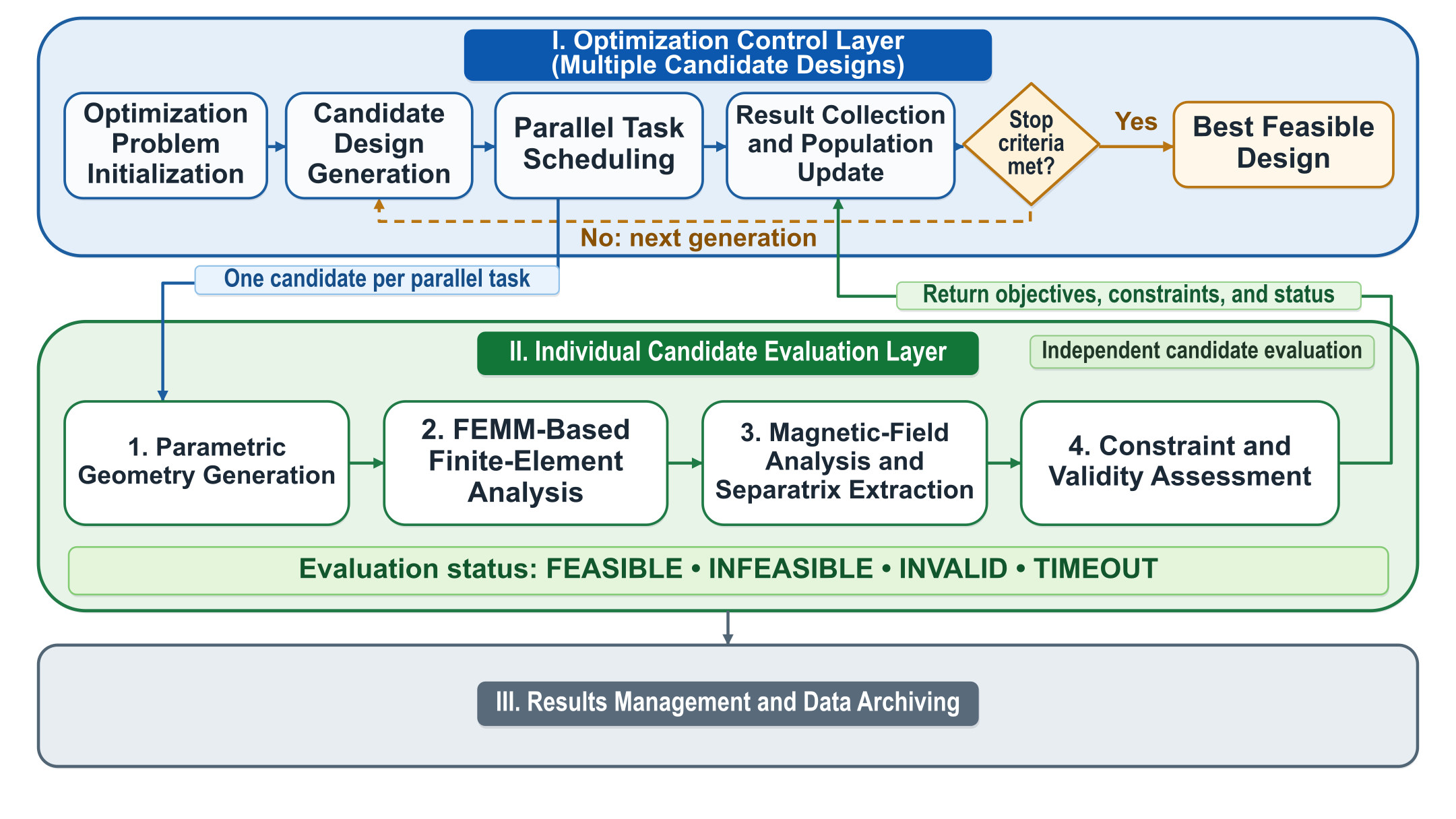}
\caption{Overall Workflow of the Automated Magnetic-Circuit Optimization Framework for HEMPTs.}
\label{fig:03}
\end{figure}

Fig.~\ref{fig:03} summarizes the architecture and data flow of the proposed automated optimization framework, which consists of an optimization control layer, an individual candidate evaluation layer, and a results management and data archiving component. The optimization controller initializes and updates a population within the discrete design space of each terminal-magnet configuration using differential evolution (DE). Candidate designs are passed to the evaluation layer for magnetic-field assessment. Previously evaluated geometries are identified for result reuse, while new geometries are dispatched as independent tasks for parallel FEMM evaluation.

Each candidate requiring a new evaluation is processed through parametric geometry generation, geometric validity checks, axisymmetric magnetostatic analysis, and magnetic-field post-processing. The target exit magnetic separatrix is extracted, and the corresponding axial span $H_{\mathrm{sep}}$ and channel-body magnetic-field parallelism metric $J_{\mathrm{body}}$ are evaluated. The evaluation layer returns these metrics together with the corresponding evaluation status to the optimization controller.

Based on the returned results, the controller updates the population according to the feasibility-first selection strategy and repeats the candidate generation and evaluation process until a termination criterion is satisfied. The best feasible design, together with the associated candidate parameters, evaluation records, and convergence history, is then reported and archived. The \href{https://gitee.com/Yin-YinjianZhao/algoplasma/tree/9c11a9c4dd64e196716b7a0831ba8f63f32b372c/paper_supplements/hempt_magnetic_optimization}{\mbox{AlgoPlasma} paper supplement}~\cite{ref:AlgoPlasma} provides Python reference scripts for the FEMM calculations and differential evolution searches for both terminal-magnet profiles. The scripts also accompany this article as Supplementary Code. The detailed geometry generation and magnetostatic evaluation procedures are presented in Section~\ref{sec:3}, while the DE strategy, constraint handling, parallel evaluation, and geometry-based result reuse are described in Section~\ref{sec:4}.

\section{Parametric Modeling and Magnetostatic Analysis}\label{sec:3}
\subsection{Parametric Geometry Generation}\label{sec:3-1}

\begin{figure}[H]
\centering
\includegraphics[width=.94\columnwidth,height=0.21\textheight,keepaspectratio]{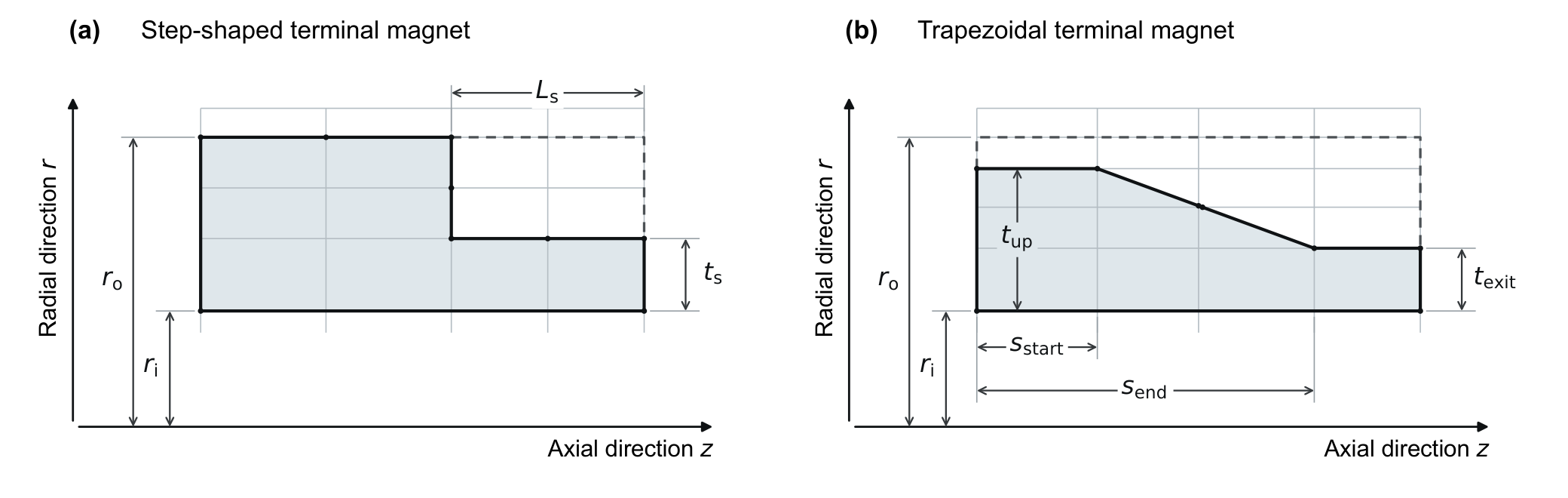}
\caption{Geometric parameterization of (a) the stepped and (b) the trapezoidal terminal magnet. The original inner and outer radii are \(r_{\mathrm{i}}\) and \(r_{\mathrm{o}}\). In (a), \(L_{\mathrm{s}}\) and \(t_{\mathrm{s}}\) are the axial cut length and remaining radial thickness. In (b), \(t_{\mathrm{up}}\) and \(t_{\mathrm{exit}}\) are the upstream and exit thicknesses, and \(s_{\mathrm{start}}\) and \(s_{\mathrm{end}}\) locate the ends of the inclined section relative to the upstream face.}
\label{fig:04}
\end{figure}

For a given design-variable vector, the corresponding geometric boundaries are first determined, followed by the generation of geometric nodes, boundary segments, and material-region labels. Both terminal-magnet profiles are generated from the reference magnetic circuit defined in Section~\ref{sec:2-1}. Fig.~\ref{fig:04} shows the geometric variables that determine the outer contour of each profile.

For the step-shaped terminal magnet, the geometry is modified by locally removing material from the outer side near the exit, as shown in Fig.~\ref{fig:04}(a). The two design variables are the axial cut length \(L_{\mathrm{s}}\) and the remaining radial thickness \(t_{\mathrm{s}}\) after cutting. Let \(r_{\mathrm{i}}\) and \(r_{\mathrm{o}}\) denote the original inner and outer radii of the terminal magnet, respectively, and let \(t_{0}\) be its original radial thickness. The radial cutting depth \(\Delta t\) is therefore expressed as

\begin{equation}
\quad\quad\Delta t = t_{0} - t_{\mathrm{s}} = r_{\mathrm{o}} - r_{\mathrm{i}} - t_{\mathrm{s}}.
\label{eq:cut-depth}
\end{equation}

Since the cut extends upstream from the magnet exit at \(z_{\mathrm{exit}}\), its starting axial position \(z_{\mathrm{cut}}\) is given by

\begin{equation}
z_{\mathrm{cut}} = z_{\mathrm{exit}} - L_{\mathrm{s}}.
\label{eq:cut-start}
\end{equation}

Accordingly, the outer radius \(r_{\mathrm{out}}(z)\) of the stepped terminal magnet is defined as

\begin{equation}
r_{\mathrm{out}}(z) = \begin{cases}
r_{\mathrm{o}}, & z_{3,\mathrm{start}} \leq z < z_{\mathrm{cut}}, \\
r_{\mathrm{i}} + t_{\mathrm{s}}, & z_{\mathrm{cut}} \leq z \leq z_{\mathrm{exit}}.
\end{cases}
\label{eq:stepped-outer-radius}
\end{equation}

where \(z_{3,\mathrm{start}}\) denotes the global axial coordinate of the upstream face of the third-stage magnet. In the geometric implementation, the axial cut-start position $z_{\mathrm{cut}}$ and the reduced outer radius $r_{\mathrm{i}}+t_{\mathrm{s}}$ are added to the original axial and radial coordinate partitions, respectively. This ensures that the step location and the modified outer boundary are explicitly represented by grid lines. The material region of each rectangular cell is then determined by evaluating the
position of its center relative to the prescribed magnet profile. Within the cutting region, cells lying between the original and reduced outer boundaries are removed from the permanent-magnet region and reassigned to the surrounding-air region. This procedure produces the stepped outer contour through the resulting structured rectangular partition.

For the trapezoidal terminal magnet, an inclined outer boundary is introduced to obtain a continuously varying radial thickness, as shown in Fig.~\ref{fig:04}(b). The four design variables are the remaining radial thicknesses at the upstream and exit ends, \(t_{\mathrm{up}}\) and \(t_{\mathrm{exit}}\), respectively, and the axial positions at which the inclined section starts and ends, \(s_{\mathrm{start}}\) and \(s_{\mathrm{end}}\), with both axial positions measured relative to the upstream face of the third-stage magnet. The corresponding global axial positions \(z_{\mathrm{s}}\) and \(z_{\mathrm{e}}\) of the ends of the inclined section are then

\begin{equation}
z_{\mathrm{s}} = z_{3,\mathrm{start}} + s_{\mathrm{start}},\quad\quad z_{\mathrm{e}} = z_{3,\mathrm{start}} + s_{\mathrm{end}}.
\label{eq:slope-endpoints}
\end{equation}

Within the inclined section, the radial thickness \(t(z)\) varies linearly according to

\begin{equation}
t(z) = t_{\mathrm{up}} + \frac{t_{\mathrm{exit}} - t_{\mathrm{up}}}{z_{\mathrm{e}} - z_{\mathrm{s}}}(z - z_{\mathrm{s}}),\quad\quad z_{\mathrm{s}} \leq z \leq z_{\mathrm{e}}.
\label{eq:slope-thickness}
\end{equation}

The corresponding outer radius is obtained from

\begin{equation}
r_{\mathrm{out}}(z) = r_{\mathrm{i}} + t(z).
\label{eq:trapezoidal-outer-radius}
\end{equation}

Outside this interval, the outer boundary remains at the corresponding end thickness. Unlike the step-shaped configuration, which is constructed using a structured coordinate partition, the trapezoidal configuration is generated using a polygon-clipping procedure. The original terminal-magnet cells intersecting the inclined boundary are clipped into permanent-magnet and surrounding-air polygons. Shared vertices are consolidated into common geometric nodes, and the boundary segments are subdivided at shared vertices to ensure a conforming connection between adjacent regions. This procedure produces an exact inclined boundary rather than approximating the trapezoidal profile with a staircase-like contour.

Before the magnetostatic solution, each candidate geometry undergoes a series of validity checks. The admissibility of the geometric dimensions is first examined to ensure that the prescribed cutting parameters produce physically valid magnet profiles. The generated geometric data are then checked for duplicate nodes, duplicate or zero-length boundary segments, and missing material-region labels. For the trapezoidal configuration, the planar partition is additionally examined using Euler\textquotesingle s relation to verify its topological consistency. Furthermore, the meridional cross-sectional area obtained from the generated geometry is compared with its analytical value calculated from the prescribed radial-thickness distribution. For the stepped and trapezoidal configurations, the corresponding analytical areas are

\begin{equation}
A_{\mathrm{step}} = (L_{3} - L_{\mathrm{s}})t_{0} + L_{\mathrm{s}}t_{\mathrm{s}}
\label{eq:stepped-area}
\end{equation}

\begin{equation}
A_{\mathrm{trap}} = s_{\mathrm{start}}t_{\mathrm{up}}\  + \frac{1}{2}(s_{\mathrm{end}} - s_{\mathrm{start}})(t_{\mathrm{up}} + t_{\mathrm{exit}}) + (L_{3} - s_{\mathrm{end}})t_{\mathrm{exit}}
\label{eq:trapezoidal-area}
\end{equation}

The agreement between these two areas provides an independent validation of the generated geometry, particularly the polygon-clipping procedure used for the trapezoidal configuration. Together, these geometric validation procedures ensure that only valid and topologically consistent magnetic-circuit configurations are passed to the subsequent FEMM-based magnetostatic analysis.

\subsection{Automated Modeling and Magnetic Field Computation Using FEMM}\label{sec:3-2}

Following the parametric geometry generation, a two-dimensional axisymmetric magnetostatic model is established in FEMM 5.0 in the meridional \(r-z\) plane to represent the three-dimensional annular magnetic circuit. To reduce the influence of artificial boundary truncation on the magnetic-field solution, an extended surrounding-air region is introduced. The nominal computational domain is defined by \(0 \leq r \leq 290\,\mathrm{mm}\) in the radial direction and \(-180 \leq z \leq 370\,\mathrm{mm}\) in the axial direction. The sensitivity of the extracted magnetic-separatrix metrics to the computational-domain size is examined in Section~\ref{sec:5-2-1}. A zero-frequency magnetostatic formulation is employed, with the azimuthal component of the magnetic vector potential serving as the field variable~\cite{ref:10}.

Material models are assigned according to the physical characteristics of the corresponding regions. Air is treated as a linear magnetic material, permanent magnets are represented by a linear permanent-magnet model with prescribed magnetization directions, and the pure-iron yoke is described using a nonlinear \(B\)--\(H\) relationship. The corresponding material parameters and magnetic models are summarized in Table~\ref{tab:01}. A zero magnetic-vector-potential condition is imposed on the outer boundary of the computational domain, while the symmetry axis is treated according to the axisymmetric formulation.

\begin{table}[H]
\centering
\caption{Material properties and magnetic models used in the FEMM simulations.}
\label{tab:01}
\small
\renewcommand{\arraystretch}{1.13}
\begin{tabular}{@{} L{.20} C{.25} C{.25} L{.30} @{}}
\toprule
\textbf{Material} & \textbf{Relative permeability} \(\mu_{\mathrm{r}}\) & \textbf{Coercive field} \(H_{\mathrm{c}}\) \textbf{(kA/m)} & \textbf{Magnetic model} \\
\midrule
Air & 1.0 & --- & Linear \\
Permanent magnet & 1.066 & 647.461 & Linear permanent-magnet model \\
Pure iron & 14872\textsuperscript{*} & --- & Nonlinear \(B\)--\(H\) curve \\
\bottomrule
\end{tabular}
\par\smallskip
\begin{minipage}{.94\linewidth}\footnotesize
Note. The relative permeability of 14872 is the initial value specified for pure iron in FEMM. Its nonlinear magnetic response is represented by 21 tabulated \(B\)--\(H\) data points.
\end{minipage}
\end{table}

Finite-element model construction and magnetostatic analysis are performed using FEMM 5.0~\cite{ref:11}, with the modeling and solution procedures automated in Python through the pyFEMM interface~\cite{ref:12}. For each candidate configuration, the generated geometric data are imported into FEMM, and the corresponding material properties, magnetization directions, and boundary conditions are assigned automatically. The finite-element mesh is then generated, and the magnetostatic problem is solved. The resulting magnetic-field data are extracted for subsequent post-processing. The initial field solution is used to obtain a preliminary estimate of the on-axis magnetic-null position, which determines the location of the local mesh refinement region in the subsequent two-stage solution procedure described in Section~\ref{sec:3-3}.

\subsection{Two-Stage Solution and Local Mesh Refinement}\label{sec:3-3}

To suppress numerical fluctuations in the extracted exit magnetic separatrix near the symmetry axis while limiting the computational cost of mesh refinement, a two-stage magnetostatic solution procedure was adopted. The magnetic field was first solved on the initial mesh to locate the on-axis magnetic null near the thruster exit. A local refinement region was then centered on this preliminary null position, and the magnetostatic problem was solved again on the regenerated mesh. The refined field solution was used to redetermine the on-axis magnetic null and extract the exit magnetic separatrix.

During the initial mesh generation, different mesh sizes are prescribed according to the requirements of individual regions. A mesh size of 0.2~mm is assigned to the permanent magnets, pure-iron yokes, and air regions adjacent to the discharge channel, whereas a finer mesh size of 0.1~mm is specified for the air region near the thruster exit. The latter region is defined by \(r < r_{\mathrm{i}}\) and \(z_{\mathrm{exit}} - 5\,\mathrm{mm} \leq z \leq z_{\mathrm{exit}} + 9\,\mathrm{mm}\). The remaining background air region is meshed automatically by FEMM. After generating the initial mesh, the first-stage magnetostatic solution is performed, and the resulting magnetic-field distribution is used for preliminary localization of the axial magnetic null.

Following the axial magnetic-null criterion defined in Section~\ref{sec:2-2}, the null is searched for within the axial interval \(\bigl[z_{\mathrm{exit}} - 3\,\mathrm{mm},\ z_{\mathrm{exit}} + 40\,\mathrm{mm}\bigr]\), with the thruster exit position \(z_{\mathrm{exit}}\) taken as the reference. A total of 241 equally spaced sampling points, including both endpoints, are defined within this interval. The axial magnetic-field component \(B_{\mathrm{z}}(0,z)\) is evaluated at each sampling point, and sign changes between adjacent points are examined to identify candidate root intervals among the resulting 240 intervals. Brent\textquotesingle s method~\cite{ref:13} is subsequently employed to determine the corresponding magnetic-null position, denoted by \(z_{0}^{(1)}\). The identified position is accepted as the basis for subsequent local mesh refinement only when a single candidate root is detected within the search interval. If no candidate root or multiple candidate roots are identified, the second-stage solution is not initiated.

Once the initial magnetic-null position has been determined, a near-axis local refinement region is established with \(z_{0}^{(1)}\) as its axial center. Its radial and axial extents are defined as

\begin{equation}
0 \leq r \leq 2\,\mathrm{mm},\quad\quad|z - z_{0}^{(1)}| \leq 2.5\,\mathrm{mm}.
\label{eq:refinement-region}
\end{equation}

\begin{figure}[H]
\centering
\includegraphics[width=.80\columnwidth,height=0.45\textheight,keepaspectratio]{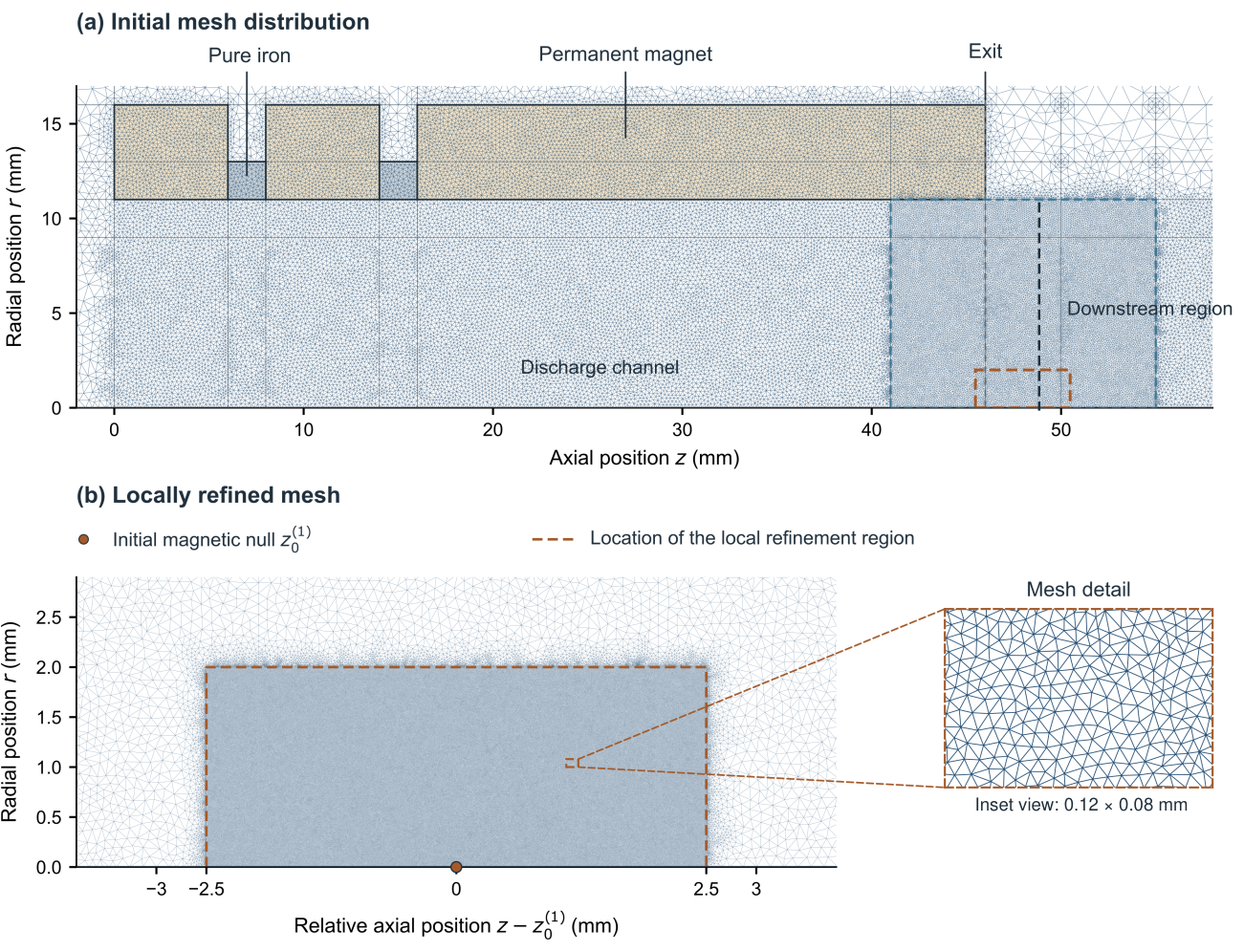}
\caption{FEMM mesh before and after near-axis refinement. (a) Initial mesh in the magnetic circuit and downstream region. (b) Refined mesh around the initial on-axis magnetic null \(z_0^{(1)}\), with an inset showing the local element detail.}
\label{fig:05}
\end{figure}

Within this region, local mesh refinement is implemented by subdividing the rectangular refinement domain into multiple air subregions and assigning the prescribed mesh size to each subregion through its corresponding block label. The prescribed local mesh size is 0.00625~mm. The initial and locally refined meshes are shown in Fig.~\ref{fig:05}(a) and Fig.~\ref{fig:05}(b), respectively.

For each candidate magnetic-circuit configuration, the local
refinement region is centered on the corresponding preliminary
magnetic-null position \(z_{0}^{(1)}\) and clipped when necessary
to remain within the computational domain. The magnetostatic
problem is then solved again on the refined mesh. With FEMM
field smoothing enabled, the refined on-axis magnetic null
\(z_{0}^{(2)}\) is determined from
\(B_{\mathrm{z}}(0,z)=0\) over the same exit-region search
interval. The result is accepted only if exactly one root is
detected within the search interval and its position lies inside
the refinement region. The accepted position is subsequently
denoted by \(z_{0}\) and used for magnetic separatrix extraction.

\subsection{Separatrix Extraction and Evaluation Metrics}\label{sec:3-4}

Before tracing the separatrix, the post-processing routine recomputes the on-axis null from the same refined field solution and checks its agreement with \(z_{0}\). For \(r > 0\), the total magnetic flux is divided by the circular area \(\pi r^{2}\) to improve numerical scaling near the axis. This normalization preserves the off-axis zero-flux contour.

Tracing begins at \(r = 0.05\,\mathrm{mm}\), with the first axial search window centered on \(z_{0}\). At each subsequent radius, the window is centered on the root accepted at the preceding radius. Each window extends up to \(0.5\,\mathrm{mm}\) on either side of its center and is divided into 12 subintervals for root bracketing. Roots bracketed by a sign change are located using Brent\textquotesingle s method~\cite{ref:13}. A tracing step is accepted only if a unique root is detected and the root meets the acceptance criteria. Otherwise, tracing is terminated and the evaluation of the candidate configuration is marked as invalid.

The branch is traced in radial increments of \(0.05\,\mathrm{mm}\) to the cylindrical evaluation surface at \(r = R_{\mathrm{eval}} = 9\,\mathrm{mm}\). The radius of this surface equals the inner radius of the ceramic channel. Its intersection with the traced branch defines the axial coordinate \(z_{\mathrm{c}}\). The numerical span \(H_{\mathrm{sep}}\) is calculated as the difference between the maximum and minimum axial coordinates over all 180 off-axis samples and the separately identified on-axis null \((0,z_{0})\).

The metric \(J_{\mathrm{body}}\) is evaluated numerically by sampling the radial and axial magnetic-field components over
\(\mathnormal{\Omega}_{\mathrm{body}}\) and applying the volume-integral definition given in Section~\ref{sec:2-2}. The sampling ranges, maximum sampling interval, and numerical integration scheme are summarized in Table~\ref{tab:02}. The resulting \(H_{\mathrm{sep}}\) and \(J_{\mathrm{body}}\) are returned to the DE optimizer for candidate evaluation.

\begin{table}[H]
\centering
\caption{Numerical settings for exit separatrix extraction and body-region magnetic-field parallelism evaluation.}
\label{tab:02}
\small
\renewcommand{\arraystretch}{0.99}
\setlength{\tabcolsep}{4pt}
\setlength{\tablecolumnwidth}{.955\linewidth}
\begin{tabular}{@{} L{.21} L{.52} C{.27} @{}}
\toprule
\textbf{Evaluation procedure} & \textbf{Parameter} & \textbf{Value} \\
\midrule
\multirow{6}{=}{Exit separatrix extraction} & First radial sampling radius, \(r_{\min}\) & 0.05~mm \\
& Outer radial sampling radius, \(R_{\mathrm{eval}}\) & 9.0~mm \\
& Radial sampling interval, \(\Delta r\) & 0.05~mm \\
& Number of radial sampling points, \(N_{\mathrm{r}}\) & 180 \\
& Local axial search window & \(\pm 0.5\,\mathrm{mm}\) \\
& Number of subintervals per local search window & 12 \\
\multirow{4}{=}{Body-field parallelism evaluation} & Radial integration range & 1--8~mm \\
& Axial integration range & \shortstack{\(z_{3,\mathrm{start}}+0.2L_3\) to\\ \(z_{3,\mathrm{start}}+0.8L_3\)} \\
& Maximum prescribed sampling interval & 0.5~mm \\
& Numerical integration scheme & Nested trapezoidal rule \\
\bottomrule
\end{tabular}
\end{table}

\section{Differential Evolution and Candidate Evaluation}\label{sec:4}
\subsection{Differential Evolution Strategy and Discrete Variable Encoding}\label{sec:4-1}

In the magnetic-circuit optimization problem considered in this study, the objective function and constraint metrics are evaluated through parametric geometric modeling, finite-element magnetic field computation, and subsequent post-processing. Therefore, an explicit analytical relationship between the design variables and the evaluation metrics is difficult to establish. Meanwhile, the two terminal-magnet configurations are defined with prescribed discrete increments. To address these characteristics, the differential evolution (DE) algorithm is employed for magnetic-circuit parameter optimization. As a population-based stochastic optimization algorithm, DE does not require gradient information and generates new candidate solutions through differential operations among population individuals, making it suitable for optimization problems coupled with numerical simulation.

This study adopts the DE/rand/1/bin strategy proposed by Storn and Price~\cite{ref:14}. The search is implemented in SciPy~\cite{ref:15} using the differential\_evolution function to generate trial vectors from the current population. Let \(G\) be the generation index and \(N_{\mathrm{P}}\) be the population size. The population at generation \(G\) is

\begin{equation}
P_{G} = \{ \bm{x}_{i,G} : i=1,\ldots,N_{\mathrm{P}} \},
\label{eq:de-population}
\end{equation}

where \(i\) indexes the individuals and \(\bm{x}_{i,G}\) contains the encoded values of the \(D\) design variables for individual \(i\) at generation \(G\). For each target individual \(\bm{x}_{i,G}\), three distinct individuals are randomly selected from the current population, excluding the target itself. Their indices are denoted by \(r_{1}\), \(r_{2}\), and \(r_{3}\). The mutant vector is then constructed as

\begin{equation}
\bm{v}_{i,G} = \bm{x}_{r_{1},G} + F\left( \bm{x}_{r_{2},G} - \bm{x}_{r_{3},G} \right),
\label{eq:de-mutation}
\end{equation}

where \(F\) is the mutation factor. Binomial crossover combines the mutant vector \(\bm{v}_{i,G}\) and the target vector \(\bm{x}_{i,G}\) to form the trial vector \(\bm{u}_{i,G}\). For each trial vector, \(j_{\mathrm{rand}}\) is randomly selected from \(\{ 1,\ldots,D\}\) to ensure that at least one component comes from the mutant vector. For each component \(j = 1,\ldots,D\), \(\ q_{j}\) is drawn independently from a uniform distribution on \(\lbrack 0,1\rbrack\). With \(C_{\mathrm{R}}\) denoting the crossover probability, the \(j\)th component \(u_{j,i,G}\) of the trial vector is given by

\begin{equation}
u_{j,i,G} = \begin{cases}
v_{j,i,G}, & \text{if } q_{j} \leq C_{\mathrm{R}}\text{ or }j = j_{\mathrm{rand}}, \\
x_{j,i,G}, & \text{otherwise}.
\end{cases}
\label{eq:de-crossover}
\end{equation}

Here, \(v_{j,i,G}\) and \(x_{j,i,G}\) are the \(j\)th components of the mutant and target vectors, respectively. After evaluation, the trial individual is compared with its corresponding target individual. The individual retained in the next generation is determined according to the objective-function value and constraint feasibility. This procedure is repeated until the prescribed convergence criterion is satisfied or the maximum number of generations is reached. Convergence is declared when all objective-function values in the current population are finite and their standard deviation does not exceed 0.1~\% of the absolute value of their mean, and the best feasible design identified during the search is obtained.

Since the geometric design variables are defined on discrete grids with prescribed increments, the DE algorithm searches over integer grid indices rather than continuous physical dimensions. For the \(j\)th design variable, let \(\Delta x_j\) denote its prescribed increment and \(k_j\) the corresponding integer index. The allowable physical range and discrete increment of each variable determine its corresponding integer search range. The physical dimension is recovered from the integer index according to

\begin{equation}
x_j = k_j\Delta x_j.
\label{eq:grid-decoding}
\end{equation}

In the numerical implementation, the \texttt{integrality} parameter of SciPy's \texttt{differential\_\allowbreak evolution} function is used to constrain the encoded search variables to integer values. After a candidate integer vector is generated, its components are multiplied by their respective increments to recover the physical design dimensions. These dimensions are then passed to the parametric geometry generation and FEMM evaluation procedures. For example, when the prescribed thickness increment is \(0.5\,\mathrm{mm}\), an integer index of 5 corresponds to a physical thickness of \(2.5\,\mathrm{mm}\). Thus, all candidate geometries evaluated during the optimization remain on the prescribed discrete design grid.

The same integer encoding and decoding procedure is applied to both terminal-magnet configurations, although their design variables differ in number and geometric definition. The corresponding design variables are summarized in Table~\ref{tab:03}.

\begin{table}[H]
\centering
\caption{Design variables and dimensions of the stepped and trapezoidal terminal-magnet design spaces.}
\label{tab:03}
\small
\renewcommand{\arraystretch}{1.13}
\begin{tabular}{@{} L{.36} C{.42} C{.22} @{}}
\toprule
\textbf{Configuration} & \textbf{Design variables} & \textbf{Dimension,} \(D\) \\
\midrule
Step-shaped configuration & \(\left( L_{\mathrm{s}},t_{\mathrm{s}} \right)\) & 2 \\
Trapezoidal configuration & \(\left( t_{\mathrm{up}},t_{\mathrm{exit}},s_{\mathrm{start}},s_{\mathrm{end}} \right)\) & 4 \\
\bottomrule
\end{tabular}
\end{table}

The corresponding variable bounds, discrete increments, and DE control parameters are specified for each optimization case in Sections~\ref{sec:5-3} and \ref{sec:5-4}.

\subsection{Candidate Evaluation and Constraint Handling}\label{sec:4-2}

Each trial individual generated by the DE algorithm is decoded into the physical design-variable vector \(\bm{x}^{(g)}\) for the corresponding terminal-magnet configuration and first subjected to geometric validity checks. If the geometry is valid, the FEMM-based magnetostatic solver and the post-processing procedures described in Section~\ref{sec:3} are used to obtain the exit-separatrix axial span \(H_{\mathrm{sep}}\), and the channel-body magnetic-field parallelism metric \(J_{\mathrm{body}}\). These quantities serve, respectively, as the objective-function value and the metric for assessing the physical constraint.

According to the optimization formulation established in Section~\ref{sec:2-2}, the sole physical constraint limits the relative contribution of the radial magnetic-field component within the channel-body region. For a candidate design \(\bm{x}^{(g)}\), the constraint residual is defined as

\begin{equation}
c(\bm{x}^{(g)}) = J_{\mathrm{body}}(\bm{x}^{(g)}) - J_{\mathrm{lim}},
\label{eq:constraint-residual}
\end{equation}

where \(J_{\mathrm{lim}}\) denotes the prescribed upper limit of the magnetic-field parallelism metric. For a geometrically valid candidate with a successfully completed numerical evaluation, the physical constraint is satisfied only when

\begin{equation}
c(\bm{x}^{(g)}) < 0,
\label{eq:feasibility}
\end{equation}

which is equivalent to \(J_{\mathrm{body}}(\bm{x}^{(g)}) < J_{\mathrm{lim}}\). 

In addition to physical constraint violations, candidate evaluations may encounter geometric invalidity, numerical computation failures, or execution timeouts. These cases have different implications and should not be treated as equivalent. An infeasible candidate has a valid geometric configuration and a successfully completed numerical evaluation, but fails to satisfy the prescribed physical constraint. In contrast, an invalid candidate fails the geometric validation or encounters an error during FEMM computation or post-processing, preventing a valid evaluation from being obtained. These statuses distinguish physical constraint violations from unsuccessful numerical evaluations; their criteria and handling procedures are summarized in Table~\ref{tab:04}.

\begin{table}[H]
\centering
\caption{Classification criteria for candidate evaluation statuses.}
\label{tab:04}
\small
\renewcommand{\arraystretch}{1.13}
\begin{tabular}{@{} L{.20} L{.80} @{}}
\toprule
\textbf{Status} & \textbf{Evaluation criteria} \\
\midrule
FEASIBLE & Geometrically valid, successfully evaluated, and \(c(\bm{x}^{(g)}) < 0\) \\
INFEASIBLE & Geometrically valid and successfully evaluated, but \(c(\bm{x}^{(g)}) \geq 0\) \\
INVALID & Geometric validation fails or an error occurs during FEMM computation or post-processing \\
TIMEOUT & Evaluation exceeds the prescribed time limit before completion \\
\bottomrule
\end{tabular}
\end{table}

Based on these evaluation results, a feasibility-first selection rule is adopted in the DE algorithm. Each trial individual is compared with its corresponding target individual according to the following rules:

\begin{itemize}
\item
  \textbf{If one candidate is feasible and the other is infeasible}, the feasible candidate is retained.
\item
  \textbf{If both candidates are feasible}, the candidate with the smaller objective-function value \(H_{\mathrm{sep}}\) is selected.
\item
  \textbf{If both candidates are infeasible}, preference is given to the candidate with the smaller constraint residual. Since only one physical constraint is imposed in the present optimization problem, this comparison is performed directly using the scalar constraint residual.
\end{itemize}

Candidates with INVALID or TIMEOUT status are assigned a large positive constraint residual and a noncompetitive objective-function value, ensuring that unsuccessful evaluations are not treated as feasible designs or favored over successfully evaluated candidates.

The resulting objective-function values, constraint residuals, and evaluation statuses are returned to the DE algorithm for individual selection and population updating.

\subsection{Geometry Canonicalization, Result Reuse, and Parallel FEMM Computation}\label{sec:4-3}

Different combinations of design variables can produce the same terminal-magnet geometry. In the stepped configuration, a zero cut length leaves the magnet unmodified regardless of the nominal remaining thickness. All such candidates are therefore represented by \((L_{\mathrm{s}},t_{\mathrm{s}})=(0,t_0)\), where \(t_0\) is the original radial thickness. In the trapezoidal configuration, when \(t_{\mathrm{up}}=t_{\mathrm{exit}}=t\), the magnet has a uniform radial thickness \(t\) along its full length. The start and end positions of the inclined section then have no effect on the outer profile. Accordingly, all admissible combinations \((t,t,s_{\mathrm{start}},s_{\mathrm{end}})\) are represented by \((t,t,0,L_3)\). The resulting parameter tuple is used both to construct the FEMM model and to identify previously evaluated geometries.

Within each batch of candidates, the evaluator groups candidates with the same geometry key and checks the cache once for each distinct key. If an evaluation record already exists, it is returned to all corresponding candidates. Each previously unevaluated geometry is assessed in a separate FEMM process with its own working directory, with up to four candidate evaluations running concurrently. The resulting objective value, constraint metric, and evaluation status are stored for subsequent requests. Within a single program execution, DE searches with different random seeds run sequentially and share these records.

\section{Results and Discussion}\label{sec:5}
\subsection{Baseline Configuration and Reference Evaluation Metrics}\label{sec:5-1}

To establish a common reference for the subsequent numerical sensitivity analyses and magnetic-circuit optimization, the original unmodified three-stage HEMPT magnetic circuit is used as the baseline configuration. In the global coordinate system defined in Section~\ref{sec:2-1}, the upstream and exit faces of the third-stage (terminal) magnet are located at \(z=16\,\mathrm{mm}\) and \(z=46\,\mathrm{mm}\), respectively, giving an axial length of \(L_3=30\,\mathrm{mm}\). Its inner and outer radii are \(r_{\mathrm{i}}=11\,\mathrm{mm}\) and \(r_{\mathrm{o}}=16\,\mathrm{mm}\), respectively, resulting in an original radial thickness of \(t_0=5\,\mathrm{mm}\). The exit face of the terminal magnet coincides with the exit plane of the ceramic channel. During the subsequent optimization, only the outer profile of the terminal magnet is varied, while all other magnetic-circuit geometries, material properties, and magnetization directions remain unchanged, as specified in Section~\ref{sec:2-1}. The baseline geometric parameters and their corresponding parameter vectors under the two parameterization schemes are summarized in Table~\ref{tab:05}. Although the two parameter vectors differ, they represent the same unmodified terminal-magnet geometry.

\begin{table}[H]
\centering
\caption{Geometric parameters and design-variable encodings of the baseline configuration.}
\label{tab:05}
\small
\renewcommand{\arraystretch}{1.13}
\begin{tabular}{@{} L{.42} C{.34} C{.24} @{}}
\toprule
\textbf{Parameter} & \textbf{Symbol} & \textbf{Baseline value} \\
\midrule
Terminal magnet length & \(L_{3}\) & 30~mm \\
Inner radius & \(r_{\mathrm{i}}\) & 11~mm \\
Original outer radius & \(r_{\mathrm{o}}\) & 16~mm \\
Original radial thickness & \(t_{0}\) & 5~mm \\
Original outer profile & --- & Unmodified \\
Baseline encoding for the step-shaped configuration & \(\left( L_{\mathrm{s}},t_{\mathrm{s}} \right)\) & \((0,5)\)~mm \\
Baseline encoding for the trapezoidal configuration & \(\left( t_{\mathrm{up}},t_{\mathrm{exit}},s_{\mathrm{start}},s_{\mathrm{end}} \right)\) & \((5,5,0,30)\)~mm \\
\bottomrule
\end{tabular}
\end{table}

After establishing the baseline geometry, the FEMM-based magnetostatic solver and magnetic-field post-processing procedure developed in Section~\ref{sec:3} are employed to evaluate the baseline configuration. The axial magnetic null on the thruster axis and the associated target magnetic separatrix are extracted, the calculated axial position of the exit-side on-axis magnetic null is \(z_{0} = 47.974808\,\mathrm{mm}\), while the intersection of the target magnetic separatrix with the cylindrical surface at \(r = 9\,\mathrm{mm}\) is located at \(z_{\mathrm{c}} = 46.917443\,\mathrm{mm}\). For the evaluated separatrix in this baseline case, the axial span is

\begin{equation}
H_{\mathrm{baseline}} = z_{\max} - z_{\min} = 1.057365\,\mathrm{mm}.
\label{eq:baseline-span}
\end{equation}

In addition, the magnetic-field distribution in the body region of the baseline configuration is quantitatively evaluated using the body-region magnetic-field parallelism metric defined in Section~\ref{sec:2} and the numerical integration method described in Section~\ref{sec:3}. For the present baseline configuration, the radial integration interval is \(1\,\mathrm{mm} \leq r \leq 8\,\mathrm{mm}\), while the axial integration interval is defined as \(20\,\% - 80\,\%\) of the terminal magnet\textquotesingle s axial length. Considering the axial starting position of the terminal magnet \(z = 16\,\mathrm{mm}\) and its axial length \(L_{3} = 30\,\mathrm{mm}\), the corresponding axial integration interval in the global coordinate system is \(22\,\mathrm{mm} \leq z \leq 40\,\mathrm{mm}\). The calculated body-region magnetic-field parallelism metric is \(J_{\mathrm{body,baseline}} = 0.003430812\).

Since the primary objective of the present optimization is to modify the geometric characteristics of the exit magnetic separatrix while maintaining the original axial magnetic-field characteristics in the channel body region, an appropriate constraint on the body-region magnetic-field parallelism is required. Accordingly, the upper limit of this metric is set to \(J_{\mathrm{lim}} = 0.01\), in order to restrict the relative contribution of the radial magnetic-field component during the optimization process and prevent excessive changes in the magnetic-field distribution within the channel body region caused by modifications to the terminal-magnet geometry.

The extracted magnetic-separatrix characteristics and evaluation metrics of the baseline configuration are summarized in Table~\ref{tab:06}.

\begin{table}[H]
\centering
\caption{Magnetic-separatrix characteristics and evaluation metrics of the baseline configuration.}
\label{tab:06}
\small
\renewcommand{\arraystretch}{1.13}
\begin{tabular}{@{} L{.52} C{.23} C{.25} @{}}
\toprule
\textbf{Characteristic} & \textbf{Symbol} & \textbf{Baseline value} \\
\midrule
Axial position of the exit-side on-axis magnetic null & \(z_{0}\) & 47.974808~mm \\
Intersection with the cylindrical surface at \(r = 9\,\mathrm{mm}\) & \(z_{\mathrm{c}}\) & 46.917443~mm \\
Axial span of the magnetic separatrix & \(H_{\mathrm{baseline}}\) & 1.057365~mm \\
Body-region magnetic-field parallelism & \(J_{\mathrm{body,baseline}}\) & 0.003430812 \\
Body-region magnetic-field constraint status & --- & Satisfied \\
\bottomrule
\end{tabular}
\end{table}

\subsection{Numerical Sensitivity}\label{sec:5-2}
\subsubsection{Computational-Domain Sensitivity Analysis}\label{sec:5-2-1}

To investigate the influence of the external air-domain size on the magnetic-field solution and the evaluation of the exit magnetic separatrix, a computational-domain sensitivity analysis was performed using the original unmodified three-stage magnetic circuit described in Section~\ref{sec:5-1} as the baseline configuration. While keeping the magnetic-circuit geometry, material properties, and permanent-magnet magnetization directions unchanged, the size of the surrounding air region was varied by introducing a computational-domain scaling factor \(s\). The outer boundaries of the computational domain were defined as

\begin{equation}
\begin{matrix}
r_{\max} & = 16 + 274s,\  & z_{\min} = - 180s,\  & z_{\max} = 46 + 324s,
\end{matrix}
\label{eq:domain-bounds}
\end{equation}

where all coordinates are expressed in mm. When \(s = 1\), the computational domain corresponds to the baseline configuration, with \(r_{\max}=290\,\mathrm{mm}\), \(z_{\min}=-180\,\mathrm{mm}\), and \(z_{\max}=370\,\mathrm{mm}\). Seven computational cases were considered, with \(s = 0.125, 0.25, 0.5, 0.75, 1.0, 1.5,\) and \(2.0\). The outer-boundary condition, prescribed mesh-size settings, near-axis local refinement parameters, and post-processing settings were kept unchanged, while only the size of the surrounding air domain was varied. The resulting magnetic-separatrix metrics are summarized in Table~\ref{tab:07}. The relative changes in \(H_{\mathrm{sep}}\) are calculated with respect to case D5 (\(s = 1\)).

\begin{table}[H]
\centering
\caption{Magnetic-separatrix metrics obtained with different computational-domain sizes.}
\label{tab:07}
\small
\renewcommand{\arraystretch}{1.13}
\begin{tabular}{@{} l r r r r r @{}}
\toprule
\textbf{Case} & \(s\) & \(z_0\) \textbf{(mm)} & \(z_{\mathrm{c}}\) \textbf{(mm)} & \(H_{\mathrm{sep}}\) \textbf{(mm)} & \textbf{Relative change (\%)} \\
\midrule
D1 & 0.125 & 48.850799 & 47.354459 & 1.496941 & +41.57 \\
D2 & 0.25 & 48.158492 & 47.007914 & 1.150734 & +8.83 \\
D3 & 0.5 & 47.998297 & 46.928942 & 1.069355 & +1.13 \\
D4 & 0.75 & 47.981578 & 46.919642 & 1.061936 & +0.43 \\
D5 & 1.00 & 47.974808 & 46.917443 & 1.057365 & 0.00 \\
D6 & 1.50 & 47.977167 & 46.919301 & 1.057867 & +0.05 \\
D7 & 2.00 & 47.971693 & 46.916917 & 1.054776 & -0.24 \\
\bottomrule
\end{tabular}
\end{table}

The computational-domain size has a noticeable influence on the evaluation of the exit magnetic separatrix. When the surrounding air domain is relatively small, considerable deviations occur in the positions of the axial magnetic null and the separatrix intersection, resulting in substantial changes in the axial span. In particular, the \(H_{\mathrm{sep}}\) obtained in the smallest computational domain D1 is 41.57~\% larger than that obtained in the baseline domain, while the corresponding difference for D2 reaches 8.83~\%. As the computational domain increases, the deviation in the axial span gradually decreases, with the relative changes for D3 and D4 reduced to 1.13~\% and 0.43~\%, respectively. For the larger computational domains D5-D7, the relative changes in \(H_{\mathrm{sep}}\) remain within 0.25~\%, indicating that further enlargement of the surrounding air region has only a minor influence on the separatrix evaluation.

Considering the results obtained using the reference computational domain (D5) and the largest domain (D7), the difference in \(H_{\mathrm{sep}}\) is only 0.002589~mm, corresponding to a relative difference of approximately 0.24~\%. The differences in the axial magnetic-null position and the separatrix intersection are also small, at approximately 0.003115~mm and 0.000526~mm, respectively. These results indicate that the computational domain adopted in the baseline configuration provides sufficient numerical accuracy for the subsequent magnetic-circuit optimization. Further enlargement of the computational domain produces only limited changes in the evaluation metrics, while increasing the computational domain and associated numerical cost. Therefore, the reference computational domain corresponding to \(s=1\) is adopted uniformly in the subsequent optimization of the stepped and trapezoidal terminal-magnet configurations, ensuring that different candidate designs are evaluated under consistent computational conditions.

\subsubsection{Sensitivity to Near-Axis Local Mesh Refinement}\label{sec:5-2-2}

To investigate the influence of near-axis local mesh refinement on the extraction of the exit magnetic separatrix, six computational cases were considered using the original unmodified magnetic circuit as the baseline configuration. The computational domain established in Section~\ref{sec:5-2-1}, magnetic-circuit geometry, material properties, and permanent-magnet magnetization directions were kept unchanged. Case M1 was calculated without near-axis local refinement, whereas M2--M6 employed the same local refinement region with prescribed mesh sizes of 0.05, 0.025, 0.0125, 0.00625, and 0.003125~mm, respectively. The radial sampling interval for magnetic separatrix extraction was fixed at 0.05~mm, and all other post-processing settings were kept consistent. The comparison between M1 and the refined cases was used to examine the effect of introducing local refinement, while M2--M6 were used to assess the influence of the local mesh size within the same refinement region.

\begin{figure}[H]
\centering
\includegraphics[width=.86\columnwidth,height=0.37\textheight,keepaspectratio]{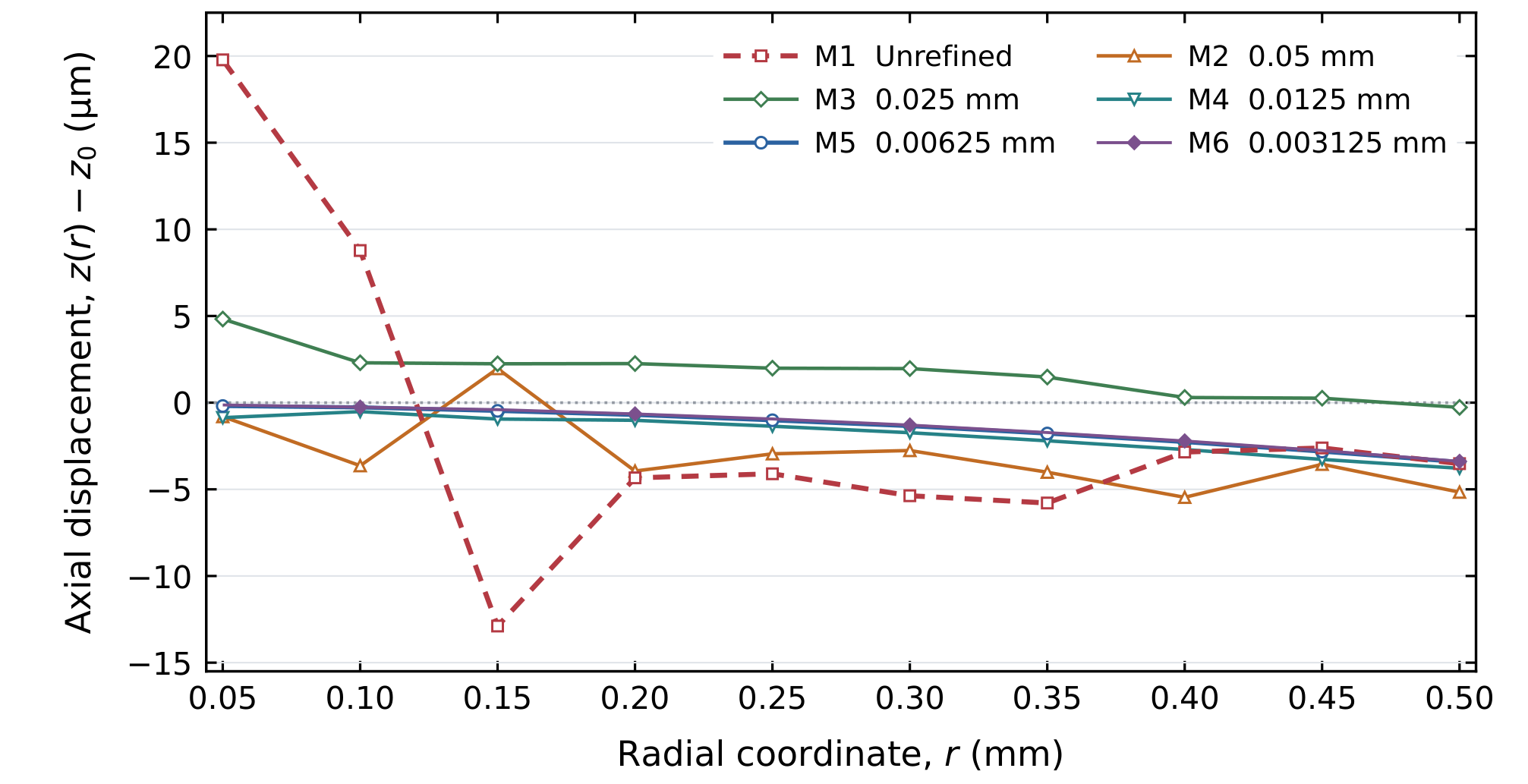}
\caption{Effect of local mesh refinement on fluctuations in the near-axis zero-flux branch. The axial displacement \(z(r)-z_0\) is measured relative to the on-axis magnetic null of each case.}
\label{fig:07}
\end{figure}

Fig.~\ref{fig:07} compares the extracted near-axis profiles of the off-axis zero-flux branch under different mesh settings. The axial displacement relative to the corresponding on-axis magnetic null, \(z(r)-z_0\), is plotted over the radial interval \(0.05 \leq r \leq 0.50\,\mathrm{mm}\). Without local refinement (M1), the zero-flux branch could still be traced throughout the examined radial interval; however, its sampled profile exhibited pronounced local non-monotonic variations. In particular, \(z(r)-z_0\) decreased by approximately \(21.67\,\mu\mathrm{m}\) as \(r\) increased from \(0.10\,\mathrm{mm}\) to \(0.15\,\mathrm{mm}\), followed by an increase of approximately \(8.55\,\mu\mathrm{m}\) between \(r=0.15\,\mathrm{mm}\) and \(r=0.20\,\mathrm{mm}\). With local mesh refinement, these local fluctuations were generally suppressed, although the degree of suppression did not vary monotonically across successive mesh levels. For M5 and M6, no local upward reversal in \(z(r)-z_0\) was observed among the sampled points within the examined near-axis region at the adopted radial sampling interval. These results indicate that local refinement suppresses non-monotonic fluctuations in the sampled near-axis zero-flux branch, with the effect being particularly evident for M5 and M6.

These near-axis fluctuations are important because \(H_{\mathrm{sep}}\) is determined by the global maximum and minimum axial coordinates of the extracted separatrix, rather than by the on-axis magnetic-null position alone. For M1, the maximum axial coordinate occurs at the first off-axis sampling point, \(r=0.05\,\mathrm{mm}\), where the branch lies approximately \(19.78\,\mu\mathrm{m}\) above the corresponding on-axis magnetic null. In contrast, the maximum axial coordinates in M5 and M6 coincide with their respective on-axis magnetic nulls.
Comparing M1 with M5, the difference in \(z_0\) is only \(0.000530\,\mathrm{mm}\), whereas the maximum axial coordinate in M1 is approximately \(0.020310\,\mathrm{mm}\) higher. Meanwhile, the minimum axial coordinate, which coincides with the cylindrical evaluation surface \(z_{\mathrm{c}}\) in both cases, is approximately \(0.001120\,\mathrm{mm}\) lower in M1. Consequently, the resulting difference in \(H_{\mathrm{sep}}\) reaches \(0.021430\,\mathrm{mm}\), corresponding to a relative deviation of approximately \(2.03\,\%\).
This comparison demonstrates that a small variation in the on-axis magnetic-null position does not necessarily ensure a stable evaluation of the separatrix axial span, since local fluctuations in the near-axis off-axis branch can shift the global axial maximum. The evaluation results for all six cases are summarized in Table~\ref{tab:08}.

\begin{table}[H]
\centering
\caption{Magnetic-separatrix metrics obtained with different near-axis local mesh settings.}
\label{tab:08}
\small
\renewcommand{\arraystretch}{1.13}
\begin{tabular}{@{} l C{.19} r r r C{.20} @{}}
\toprule
\textbf{Case} & \textbf{Local mesh (mm)} & \(z_0\) \textbf{(mm)} & \(z_{\mathrm{c}}\) \textbf{(mm)} & \(H_{\mathrm{sep}}\) \textbf{(mm)} & \textbf{Relative change (\%)} \\
\midrule
M1 & No refinement & 47.975338 & 46.916323 & 1.078795 & +2.03 \\
M2 & 0.0500 & 47.972756 & 46.915485 & 1.059238 & +0.18 \\
M3 & 0.0250 & 47.971685 & 46.917451 & 1.059060 & +0.16 \\
M4 & 0.01250 & 47.973328 & 46.916509 & 1.056818 & -0.05 \\
M5 & 0.00625 & 47.974808 & 46.917443 & 1.057365 & 0.00 \\
M6 & 0.003125 & 47.971575 & 46.915800 & 1.055775 & -0.15 \\
\bottomrule
\end{tabular}
\end{table}

For both M5 and M6, no local upward reversal in the sampled near-axis zero-flux branch is observed at the adopted radial sampling interval. A further comparison shows that the value of \(H_{\mathrm{sep}}\) for M6 is only approximately \(0.001590\,\mathrm{mm}\) lower than that for M5, corresponding to a relative difference of about \(0.15\,\%\). In contrast, the number of finite-element elements in M6 is approximately 3.47 times that in M5, while the measured FEMM field-solution time, including automatic meshing, increases from approximately 4.36 s to 20.19 s, corresponding to a factor of about 4.63. Thus, further mesh refinement produces only a marginal change in the evaluated separatrix axial span at a substantially higher computational cost. Considering the near-axis branch characteristics, the stability of the evaluation metric, and computational efficiency, a local mesh size of \(0.00625\,\mathrm{mm}\) (M5) is therefore adopted as the common setting for the subsequent magnetic-circuit optimization.

\subsection{Optimization of the Stepped Terminal Magnet}\label{sec:5-3}

Based on the parametric modeling and numerical settings established in the preceding sections, optimization was first performed for the stepped configuration of the terminal magnet. During the optimization, only the cutting length \(L_{\mathrm{s}}\) and the remaining thickness \(t_{\mathrm{s}}\) after cutting were selected as design variables. The range of \(L_{\mathrm{s}}\) was set to 1--30~mm with an interval of 1~mm, while \(t_{\mathrm{s}}\) varied from 2 to 4~mm with an interval of 0.5~mm. The original uncut configuration, \((L_{\mathrm{s}},t_{\mathrm{s}})\)=(0,5)~mm, was also included separately in the evaluation, resulting in a total of 151 distinct candidate configurations. The differential evolution algorithm employed the DE/rand/1/bin strategy, with the specific control parameters listed in Table~\ref{tab:10}.

\begin{table}[H]
\centering
\caption{Differential evolution parameters for the stepped terminal magnet optimization.}
\label{tab:10}
\small
\renewcommand{\arraystretch}{1.13}
\begin{tabular}{@{} l c @{}}
\toprule
\textbf{Parameter} & \textbf{Value} \\
\midrule
DE strategy & DE/rand/1/bin \\
Population size, \(N_{\mathrm{P}}\) & 24 \\
Mutation factor, \(F\) & 0.5--1.0 \\
Crossover probability, \(C_{\mathrm{R}}\) & 0.7 \\
Maximum number of generations & 40 \\
Number of independent runs & 4 \\
Random seeds & 42, 43, 44, 45 \\
\bottomrule
\end{tabular}
\end{table}

\begin{figure}[H]
\centering
\includegraphics[width=.86\columnwidth,height=0.37\textheight,keepaspectratio]{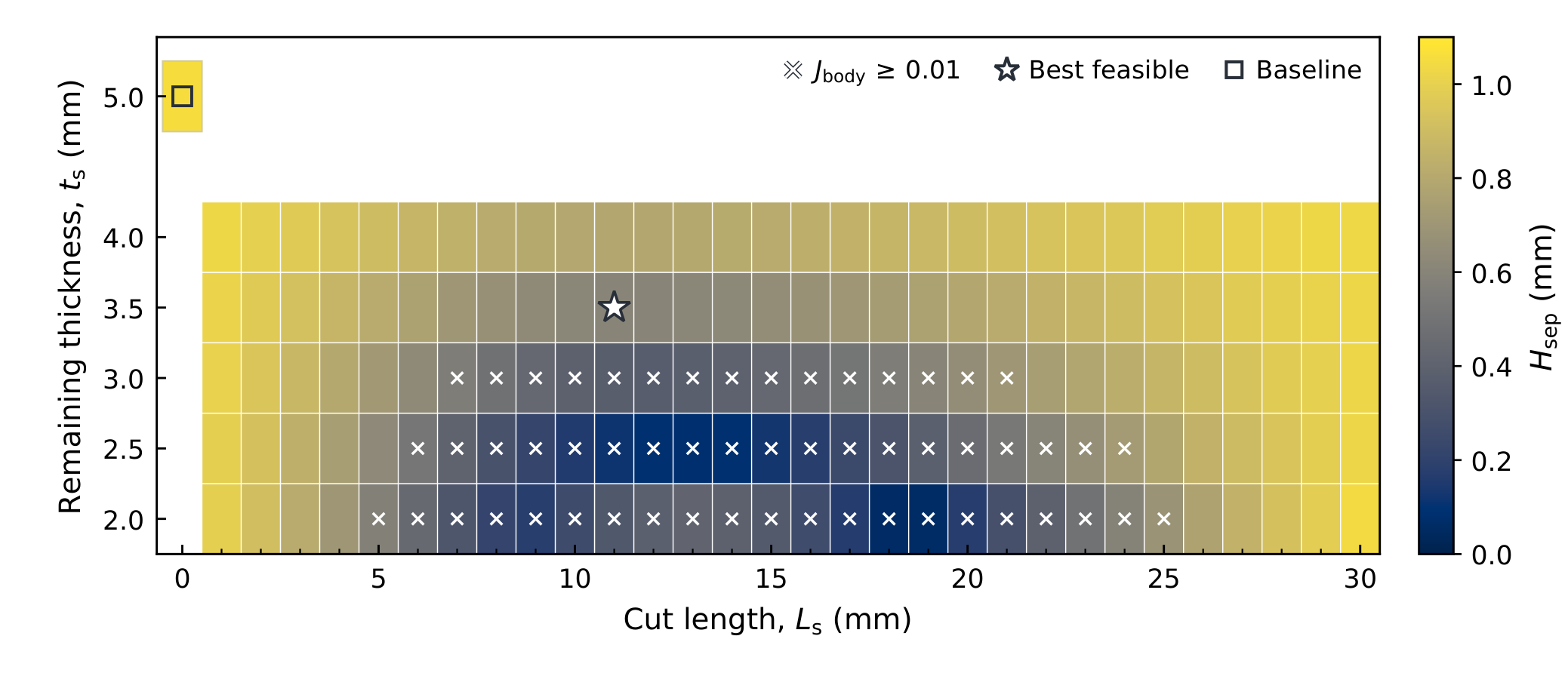}
\caption{Magnetic separatrix axial span and constraint feasibility across the discrete stepped-magnet design space.}
\label{fig:08}
\end{figure}

Fig.~\ref{fig:08} presents the distribution of the magnetic separatrix axial span and the feasibility of the body-region magnetic-field constraint across the 151 candidate configurations. The values of \(H_{\mathrm{sep}}\) vary considerably with different combinations of cutting parameters. Combinations involving smaller remaining thicknesses and larger cutting lengths can yield smaller separatrix spans for certain configurations; however, some of these designs violate the body-region magnetic-field constraint. Among the 151 candidates, 96 satisfy the constraint, whereas 55 are infeasible. Constraint violations are mainly concentrated in the region with remaining thicknesses of 3.0~mm or less, whereas all configurations with remaining thicknesses of 3.5~mm or greater satisfy the constraint. Exhaustive evaluation of the design space identifies \((L_{\mathrm{s}},t_{\mathrm{s}})\)=(11,3.5)~mm as the best feasible configuration, yielding an \(H_{\mathrm{sep}}\) of 0.607997~mm and a \(J_{\mathrm{body}}\) of 0.009543. These results indicate that the cutting parameters influence the exit magnetic separatrix and the magnetic-field characteristics in the main channel to different extents, and that minimizing the objective function alone does not necessarily lead to a feasible design.

To verify the search results of the differential evolution algorithm, four independent searches were conducted using different random seeds. The searches terminated after 18, 21, 25, and 18 generations, respectively, and all converged to an \(H_{\mathrm{sep}}\) of 0.607997~mm. Comparison with the exhaustive evaluation of all 151 candidate configurations shows that the best feasible solution obtained by DE coincides with the best feasible configuration in the prescribed discrete design space, namely, \((L_{\mathrm{s}},t_{\mathrm{s}})\)=(11,3.5)~mm. This agreement demonstrates that the automated optimization framework can effectively search the specified discrete design space and identify its best feasible design.

\begin{figure}[H]
\centering
\includegraphics[width=.87\columnwidth,height=0.46\textheight,keepaspectratio]{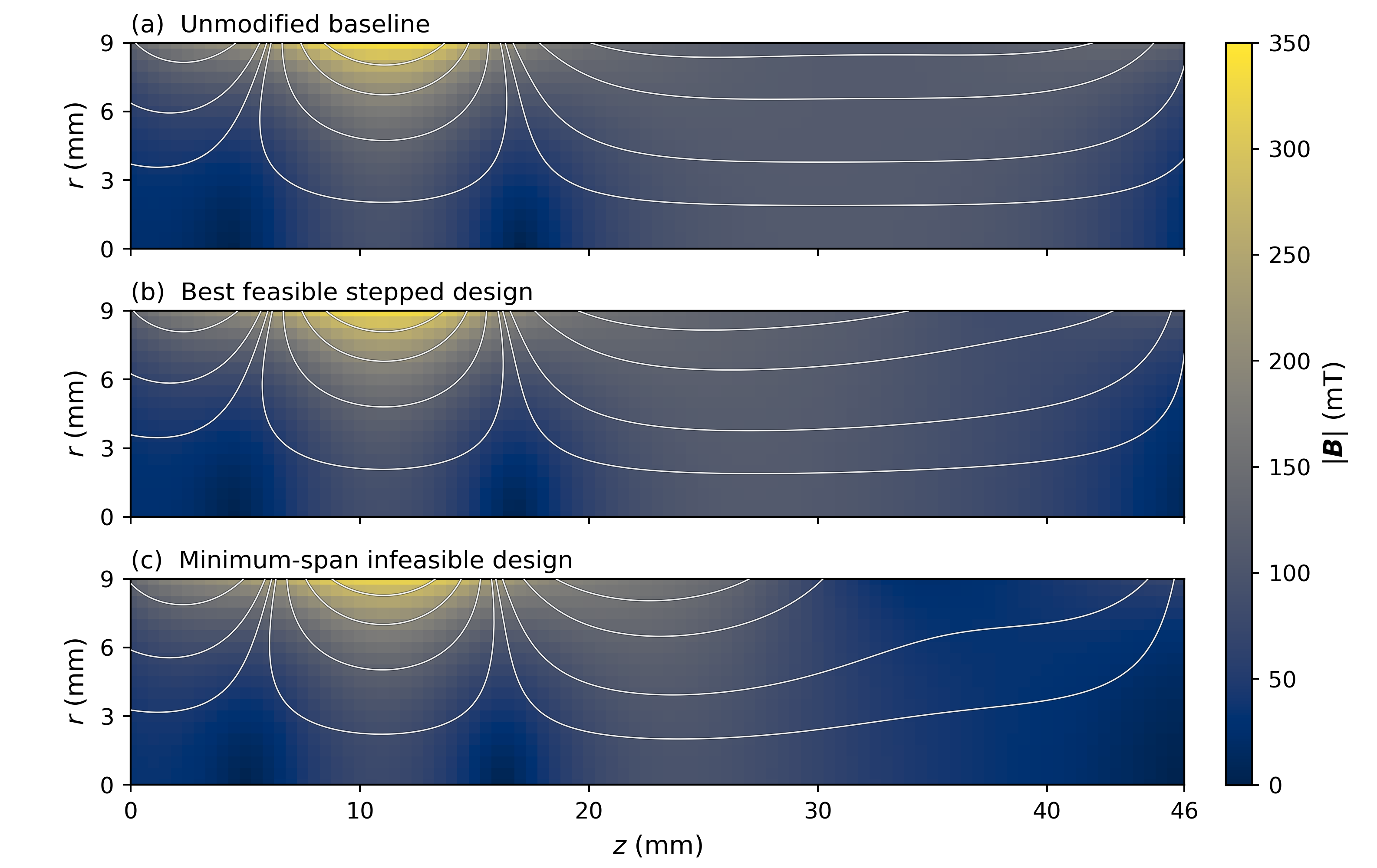}
\caption{Magnetic flux density magnitude and representative field lines in the discharge channel for (a) the unmodified baseline, (b) the best feasible stepped design, and (c) the minimum-span infeasible design.}
\label{fig:09}
\end{figure}

To further investigate the influence of stepped cutting on the magnetic-field distribution, three representative configurations were selected for comparison: the original baseline configuration, the best feasible configuration, and the configuration with the smallest magnetic separatrix span in the entire design space that violates the constraint. Their respective design parameters are (0,5), (11,3.5), and (18,2.0)~mm. Fig.~\ref{fig:09} shows the magnetic-field magnitude distributions of these three configurations. The baseline and best feasible configurations exhibit relatively similar overall magnetic-field distributions, with the main characteristics of the magnetic field in the body region largely preserved, although some changes occur in the terminal-magnet region. In comparison, the minimum-span infeasible configuration exhibits more pronounced changes in magnetic-field magnitude near the exit, indicating that more extensive cutting of the terminal magnet leads to greater modifications of the original magnetic-field distribution. In terms of the body-region magnetic-field parallelism, the \(J_{\mathrm{body}}\) values of the baseline and best feasible configurations are 0.003431 and 0.009543, respectively, both satisfying the constraint. By contrast, the value for the minimum-span infeasible configuration reaches 0.043825, substantially exceeding the prescribed limit.

\begin{figure}[H]
\centering
\includegraphics[width=.88\columnwidth,height=0.42\textheight,keepaspectratio]{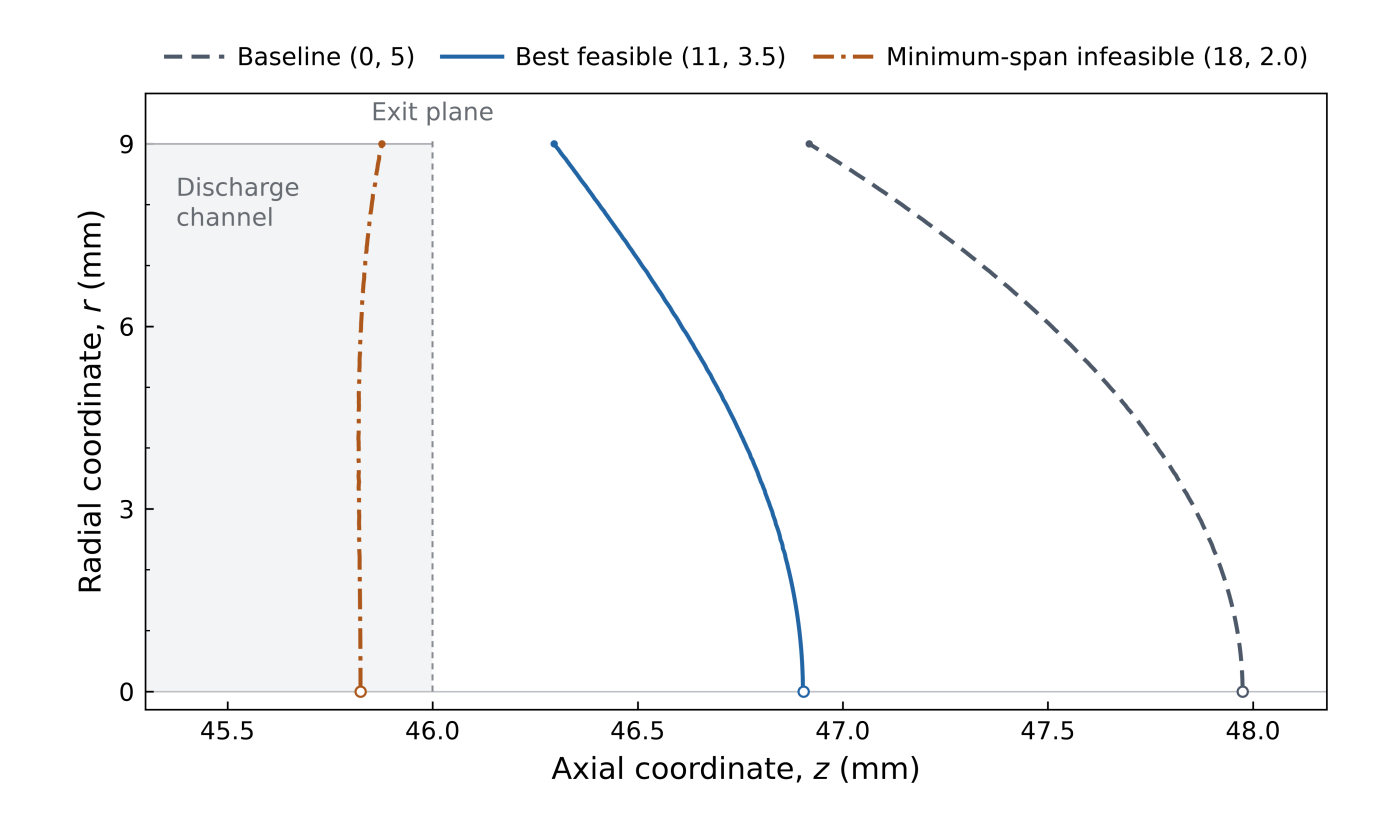}
\caption{Magnetic separatrix profiles near the discharge channel exit for the unmodified baseline, the best feasible stepped design, and the minimum-span infeasible design. The legend gives the design variables \((L_{\mathrm{s}},t_{\mathrm{s}})\) in millimetres.}
\label{fig:10}
\end{figure}

Fig.~\ref{fig:10} further compares the exit magnetic separatrices of the three configurations. The baseline configuration exhibits a relatively pronounced axial curvature, with a magnetic separatrix span of 1.057365~mm. After adopting the optimized stepped configuration, the magnetic separatrix shifts upstream as a whole, and its axial span decreases to 0.607997~mm, representing a reduction of 42.50~\% relative to the baseline. This result demonstrates that modifying the outer profile of the terminal magnet can effectively alter the position and axial distribution of the exit magnetic separatrix. For the minimum-span infeasible configuration, the magnetic separatrix becomes further compressed and approaches a nearly vertical profile in the \(r - z\) plane, lying predominantly within the channel upstream of the exit plane. Its axial span decreases to only 0.056889~mm, corresponding to a 94.62~\% reduction relative to the baseline, but the body-region magnetic-field parallelism of this configuration substantially violates the prescribed constraint. These results indicate that simply minimizing the axial span of the magnetic separatrix may lead to considerable changes in the magnetic-field characteristics of the main channel. Considering both the magnetic separatrix regulation and the body-region magnetic-field constraint, the configuration with \((L_{\mathrm{s}},t_{\mathrm{s}})\)=(11,3.5)~mm is ultimately identified as the best feasible stepped-magnet design.

In summary, the optimization of the stepped terminal magnet effectively reduces the axial span of the exit magnetic separatrix within the prescribed discrete design space while maintaining the body-region magnetic-field constraint. The resulting configuration provides a reference for the subsequent optimization of the trapezoidal terminal magnet and the comparative evaluation of different magnet configurations.

\subsection{Optimization of the Trapezoidal Terminal Magnet}\label{sec:5-4}

Based on the trapezoidal parameterization described in Section~\ref{sec:3-1}, an independent optimization was conducted for the trapezoidal terminal-magnet configuration. Four design variables were considered: the remaining thickness at the upstream end \(t_{\mathrm{up}}\), the remaining thickness at the exit end \(t_{\mathrm{exit}}\), the slope starting position \(s_{\mathrm{start}}\), and the slope ending position \(s_{\mathrm{end}}\). The ranges of \(t_{\mathrm{up}}\) and \(t_{\mathrm{exit}}\) were both set to 2.0--5.0~mm, with a discrete interval of 0.5~mm. The ranges of \(s_{\mathrm{start}}\) and \(s_{\mathrm{end}}\) were 0--29~mm and 1--30~mm, respectively, with a discrete interval of 1~mm. The differential evolution algorithm employed the DE/rand/1/bin strategy, with its control parameters summarized in Table~\ref{tab:11}.

\begin{table}[H]
\centering
\caption{Differential evolution settings for optimization of the trapezoidal terminal magnet.}
\label{tab:11}
\small
\renewcommand{\arraystretch}{1.13}
\begin{tabular}{@{} l c @{}}
\toprule
\textbf{Parameter} & \textbf{Value} \\
\midrule
DE strategy & DE/rand/1/bin \\
Population size, \(N_{\mathrm{P}}\) & 40 \\
Mutation factor, \(F\) & 0.5--1.0 \\
Crossover probability, \(C_{\mathrm{R}}\) & 0.7 \\
Maximum number of generations & 100 \\
Number of independent runs & 5 \\
Random seeds & 60, 61, 62, 63, 64 \\
\bottomrule
\end{tabular}
\end{table}

\begin{figure}[H]
\centering
\includegraphics[width=.76\columnwidth,height=0.49\textheight,keepaspectratio]{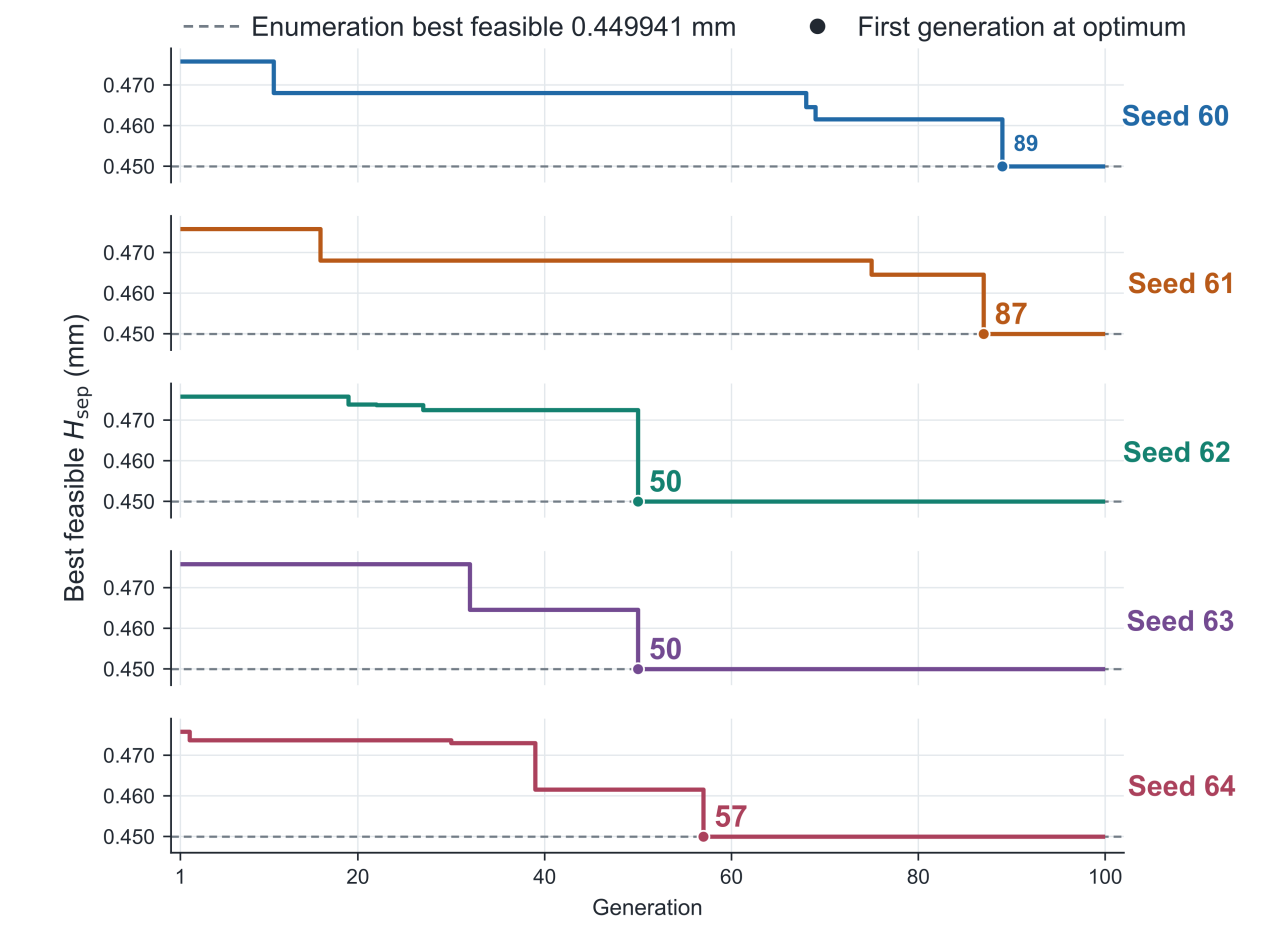}
\caption{Convergence of differential evolution for the trapezoidal terminal-magnet optimization across five random seeds.}
\label{fig:11}
\end{figure}

Fig.~\ref{fig:11} presents the convergence histories of the five independent DE searches. All five runs identified the same best feasible configuration, namely \((t_{\mathrm{up}},t_{\mathrm{exit}},s_{\mathrm{start}},s_{\mathrm{end}}) = (4,2,2,30)\,\mathrm{mm}\). This solution was first reached at generations 89, 87, 50, 50, and 57 for seeds 60--64, respectively. Each run was carried through the prescribed maximum of 100 generations. Across the five searches, a total of 5,921 distinct configurations, including the baseline, were evaluated, corresponding to approximately 30.3~\% of the complete design space. These results demonstrate that the DE algorithm can consistently identify the best feasible design while substantially reducing the number of FEMM evaluations required.

\begin{figure}[H]
\centering
\includegraphics[width=.90\columnwidth,height=0.48\textheight,keepaspectratio]{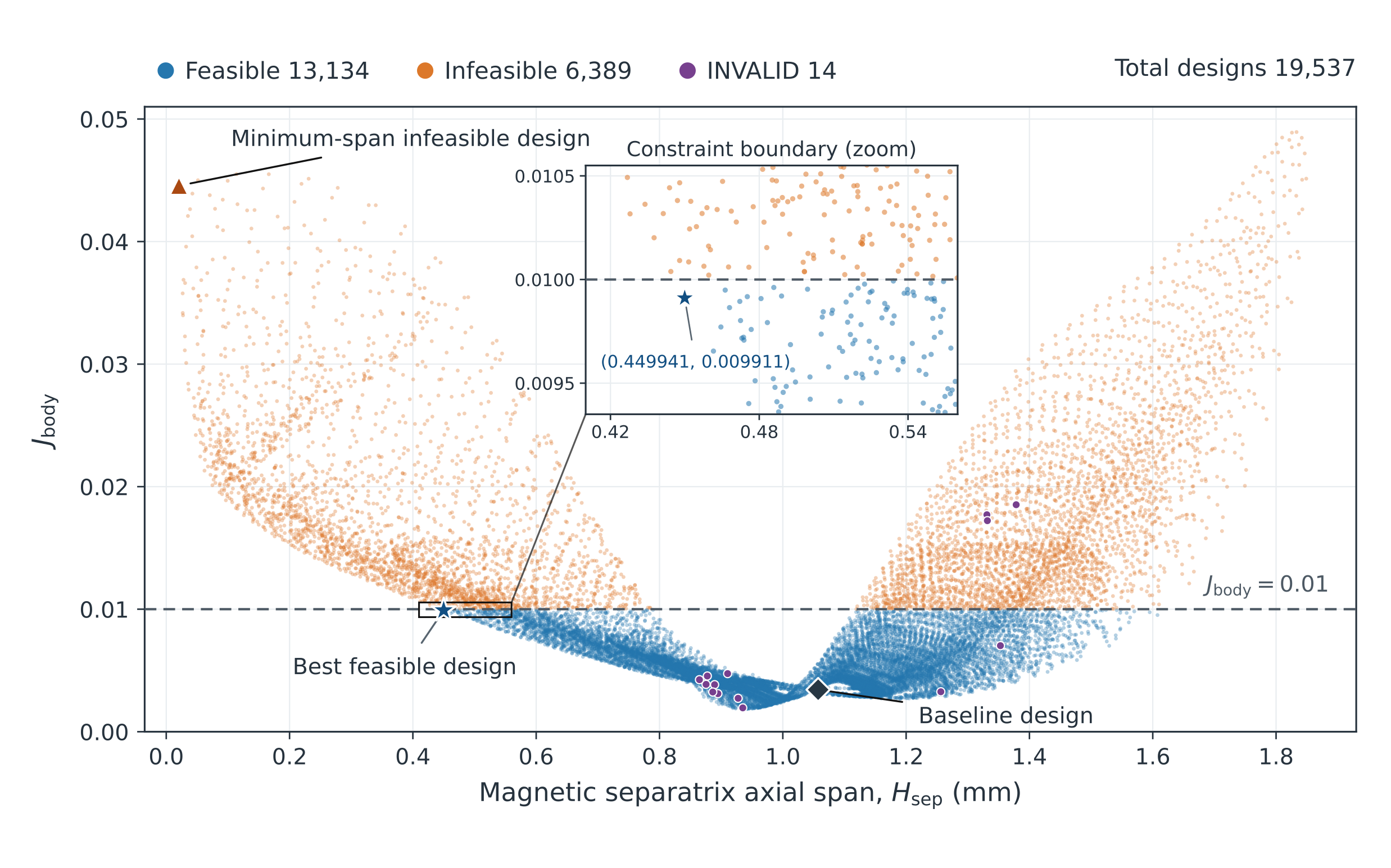}
\caption{Distribution of magnetic separatrix axial span \(H_{\mathrm{sep}}\) and body-region magnetic-field parallelism \(J_{\mathrm{body}}\) for the 19,537 trapezoidal designs successfully evaluated by FEMM.}
\label{fig:12}
\end{figure}

Fig.~\ref{fig:12} further illustrates the distribution of the complete design space in terms of \(H_{\mathrm{sep}}\) and \(J_{\mathrm{body}}\). Of the 19,537 candidate configurations, 19,523 were successfully evaluated during the initial enumeration, comprising 13,134 feasible and 6,389 infeasible designs. The remaining 14 cases were initially assigned an INVALID status, because an edge of the local refinement box was too close to an existing axial partition, preventing the corresponding air block label from being placed. After the missing labels were added, all 14 configurations were re-evaluated successfully. The results reveal a clear trade-off between separatrix regulation and the preservation of the main-channel magnetic-field characteristics. In particular, configurations with extremely small \(H_{\mathrm{sep}}\) do not necessarily satisfy the prescribed constraint. For example, the minimum-span infeasible configuration exhibits an \(H_{\mathrm{sep}}\) of only 0.020657~mm, but its \(J_{\mathrm{body}}\) reaches 0.044561, substantially exceeding the allowable limit. Under the adopted mesh and integration settings, the best feasible configuration among the 19,537 successfully evaluated candidates is \((4,2,2,30)\,\mathrm{mm}\), with \(H_{\mathrm{sep}}=0.449941\,\mathrm{mm}\) and \(J_{\mathrm{body}}=0.009911\). This result agrees with the solution obtained from all five DE searches, supporting the effectiveness of the proposed optimization framework.

To assess the sensitivity of the selected design to the numerical settings,
this design and three competing designs from the enumeration were
re-evaluated by independently refining the finite-element mesh in the channel
body and reducing the quadrature sampling interval. The selected design
\((4,2,2,30)\,\mathrm{mm}\) satisfied \(J_{\mathrm{body}} < 0.01\) in all tested settings, with a maximum \(J_{\mathrm{body}}\) of 0.009929. Among the
candidates that satisfied the constraint in all six settings tested for all
four designs, it had the smallest \(H_{\mathrm{sep}}\) in each of those settings.

\begin{figure}[H]
\centering
\includegraphics[width=.92\columnwidth,height=0.49\textheight,keepaspectratio]{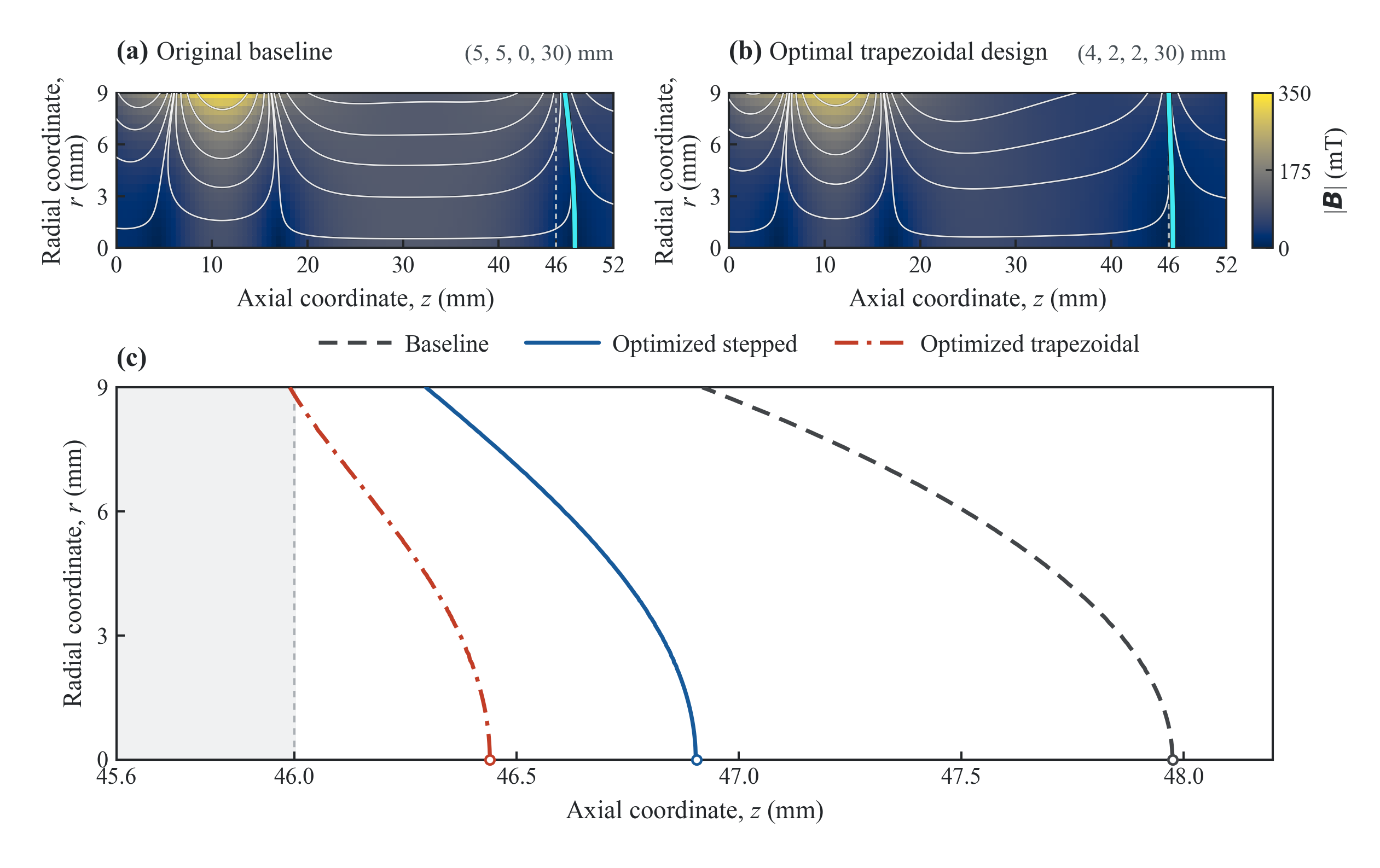}
\caption{Magnetic field and exit separatrix comparison for the terminal-magnet designs. (a, b) Magnetic flux density magnitude \(\lvert\bm{B}\rvert\) and representative field lines for the unmodified baseline and the optimal trapezoidal design, respectively. (c) Exit magnetic separatrix profiles for the baseline, optimized stepped, and optimized trapezoidal designs. The vertical dotted line marks the discharge channel exit at \(z = 46\,\mathrm{mm}\).}
\label{fig:13}
\end{figure}

To further examine the magnetic-field changes introduced by the optimized trapezoidal profile, Fig.~\ref{fig:13}(a) and (b) compare the magnetic-field magnitude and magnetic-flux contours of the original baseline and the optimized trapezoidal configuration. The upstream cusp-related magnetic-field structure remains broadly similar, whereas more pronounced changes occur in the exit region. Meanwhile, the body-region magnetic-field parallelism index increases from 0.003431 for the baseline to 0.009911 for the optimized design, but remains below the prescribed limit of 0.01. This indicates that the exit magnetic-field topology can be effectively modified while maintaining the required constraint on the main-channel magnetic field.

Fig.~\ref{fig:13}(c) further compares the magnetic separatrices of the baseline, optimized stepped, and optimized trapezoidal configurations. The corresponding axial spans are 1.057365, 0.607997, and 0.449941~mm, respectively. Compared with the baseline, the optimized trapezoidal configuration reduces \(H_{\mathrm{sep}}\) by 57.45~\%. It also achieves a further 26.00~\% reduction relative to the optimized stepped configuration. The trapezoidal profile therefore provides additional control over the exit magnetic separatrix while satisfying the body-region magnetic-field constraint. Accordingly, \((t_{\mathrm{up}},t_{\mathrm{exit}},s_{\mathrm{start}},s_{\mathrm{end}})\)=(4,2,2,30)~mm is identified as the best feasible trapezoidal configuration.

\section{Conclusions}\label{sec:6}

An automated magnetic-circuit optimization method for high-efficiency multistage plasma thrusters (HEMPT) was developed by integrating parametric geometry modeling, axisymmetric magnetostatic finite-element analysis, automatic extraction of the exit magnetic separatrix, and differential evolution (DE). The axial span of the exit magnetic separatrix was adopted as the optimization objective, while the magnetic-field parallelism in the channel-body region was imposed as a constraint. Both stepped and trapezoidal terminal-magnet configurations were optimized. Sensitivity tests on the baseline configuration informed the choice of computational domain size and near-axis mesh size for the subsequent optimization.

The results show that the optimal feasible stepped configuration is \((L_{\mathrm{s}},t_{\mathrm{s}}) = (11,3.5)\,\mathrm{mm}\), yielding a separatrix axial span of 0.607997~mm, corresponding to a 42.50~\% reduction relative to the baseline configuration. For the trapezoidal configuration, the optimal feasible design is \((t_{\mathrm{up}},t_{\mathrm{exit}},s_{\mathrm{start}},s_{\mathrm{end}}) = (4,2,2,30)\,\mathrm{mm}\), with an axial span of 0.449941~mm. This represents a 57.45~\% reduction relative to the baseline and a further 26.00~\% reduction relative to the optimized stepped configuration. Both optimized configurations satisfy the prescribed constraint on the magnetic-field parallelism metric in the channel-body region. Consistent results from independent DE searches and discrete design-space evaluations confirm the effectiveness of the proposed optimization method.

The present study focuses on optimizing the outer contour of the terminal magnet under axisymmetric magnetostatic conditions. The effects of the optimized magnetic configurations on plasma discharge characteristics, electron transport, and wall erosion have not yet been directly investigated. Future work will combine plasma simulations and experimental investigations to further examine the influence of magnetic-circuit optimization on internal plasma processes. Additional magnetic-field and plasma-performance indicators, together with expanded design variables and constraints, will also be considered to achieve more comprehensive magnetic-circuit optimization.

\section*{Data availability}

The data that support the findings of this study are available from the corresponding author upon reasonable request.

\section*{Declaration of competing interest}

The authors declare that they have no known competing financial
interests or personal relationships that could have appeared to
influence the work reported in this paper.

\section*{Acknowledgments}
The authors acknowledge support from the National Natural Science Foundation of China under Grant No.~U25B20235.

\section*{Declaration of generative AI and AI-assisted technologies in the manuscript preparation process}

The authors used OpenAI Codex to help check the English in the manuscript, prepare the figures, and write the computer code used in this study.

\bibliographystyle{elsarticle-num-names}
\bibliography{references}
\end{document}